\documentclass[twocolumn]{aastex702}

\usepackage{natbib, amsmath}
\usepackage{caption}
\usepackage{subcaption}
\usepackage{graphicx}
\usepackage{url}
\usepackage{verbatim}
\usepackage{color,soul}
\usepackage{hyperref}

\newcommand{\Htwo}{\rm H_2}
\newcommand{\Gknot}{G_0}
\newcommand{\Rneff}{\langle Rn \rangle_{\rm eff}}
\newcommand{\Ntrans}{N_{\rm trans}}
\newcommand{\Ntwentyone}{N_{21}}
\newcommand{\Gz}{G_0}

\begin{document}

\title{The Molecular Cloud Lifecycle. III. Mapping H$_2$ Formation Rates in Different Environments}
\newcommand{\Rutgers}{\affiliation{Rutgers University, Department of Physics and Astronomy, Piscataway, NJ, USA}}

\newcommand{\CfA}{\affiliation{Center for Astrophysics $\vert$ Harvard \& Smithsonian, 60 Garden Street, Cambridge, MA, USA}}

\newcommand{\CCA}{\affiliation{Center for Computational Astrophysics, Flatiron Institute, 162 Fifth Avenue, New York, NY 10010, USA}}

\newcommand{\Technion}{\affiliation{Technion -- Israel Institute of Technology, Haifa, Israel}}

\newcommand{\TelAviv}{\affiliation{School of Physics and Astronomy, Tel Aviv University, Ramat Aviv 69978, Israel}}

\newcommand{\UofA}{\affiliation{Steward Observatory, Department of Astronomy, University of Arizona, 933 N Cherry Ave, Tucson AZ 85719}}

\newcommand{\JPL}{\affiliation{Jet Propulsion Laboratory, California Institute of Technology, Pasadena, CA 91109, USA}}

\newcommand{\ObsevetoireParis}{\affiliation{Observatoire de Paris, Université PSL, Sorbonne Université, LERMA, 75014, Paris, France}}

\newcommand{\ParisSaclay}{\affiliation{Laboratoire de Physique de l'École Normale Supérieure, ENS, Université PSL, CNRS, Sorbonne Université, Université de Paris, 75005, Paris, France}}

\newcommand{\Monash}{\affiliation{Monash University, 10 College Walk, Monash University, Clayton, VIC 3800, Australia}}

\newcommand{\NYU}{\affiliation{Center for Cosmology and Particle Physics, New York University, 726 Broadway, New York, 10003, NY, USA}}

\author[0009-0004-0577-2496]{Madisen Johnson}
\Rutgers
\email{madisen.johnson@rutgers.edu}

\author[0000-0001-5817-5944]{Blakesley Burkhart}
\Rutgers
\CCA
\email{bburkhart@flatironinstitute.org}

\author[0000-0003-3948-6813]{Uri Malamud}
\Technion
\email{urimala@technion.ac.il}

\author[0000-0002-0404-003X]{Shmuel Bialy}
\Technion
\email{sbialy@technion.ac.il}

\author[0000-0003-0060-8887]{Benjamin Godard}
\ObsevetoireParis
\ParisSaclay
\email{benjamin.godard@obspm.fr}

\author[0000-0002-9583-5216]{Thavisha Dharmawardena}
\Monash
\CCA
\NYU
\email{tdharmawardena@flatironinstitute.org}

\begin{abstract}
The formation and destruction of molecular hydrogen (H$_2$) regulate the molecular content and evolution of the interstellar medium (ISM), yet mapping these processes across molecular clouds remains observationally challenging. We develop an observational framework for estimating spatially resolved H$_2$ formation and destruction rates, calibrating the formation prescription with non-equilibrium \textsc{ramses} simulations of the multiphase ISM. The effective formation rate follows a broken power law in total hydrogen column density, with characteristic normalizations of $k_{\rm WNM}=7.9\times10^{-18}$ and $k_{\rm CNM}=3.2\times10^{-16}\ {\rm s}^{-1}$. The transition column scales with the incident far-ultraviolet radiation field as $N_{\rm trans}\propto G_0^{0.89}$ and approximately marks the column at which the probability of encountering cold neutral medium gas reaches 50\%. Applying this prescription to the nearby Eos molecular cloud, we infer mean formation and destruction rate surface densities of $1.53\times10^{-2}$ and $0.30\ \rm M_\odot \ {\rm pc}^{-2} \ {\rm Myr}^{-1}$, respectively. While photodissociation dominates across much of the cloud, the CO bright MBM~40 region exhibits enhanced formation. This framework provides a means of mapping molecular hydrogen cycling in nearby clouds and relating its evolution to the physical conditions of the multiphase ISM.

\end{abstract}

\section{Introduction}
\label{sec:intro}

Molecular hydrogen ($\Htwo$) is the most abundant molecule in the universe and the primary constituent of molecular clouds (MCs), the sites of star formation in galaxies \citep{McKee2007, Kennicutt2012}. The formation and destruction of $\Htwo$ regulate the molecular content of the interstellar medium (ISM) and play a central role in the galactic baryon cycle: the assembly of diffuse atomic gas into molecular clouds, the survival and dispersal of those clouds, and their eventual conversion of gas into stars \citep{Tacconi2020, Chevance2023}. Understanding these processes therefore requires characterizing not only the abundance of molecular gas, but also the rates at which it forms and is destroyed. Inferring these rates from observations, however, remains challenging because they depend on the local physical conditions and structure of the ISM, including the density, temperature, and strength of the ambient radiation field.

Molecular hydrogen forms primarily on the surfaces of interstellar dust grains, where hydrogen atoms adsorb, migrate, and recombine before returning to the gas phase as molecules \citep{Hollenbach1971, Jura1974, Wakelam2017}. Under typical interstellar conditions, this process is characterized by a formation rate coefficient of approximately $R \approx 3 \times 10^{-17}$~cm$^3$~s$^{-1}$ \citep{Jura1974}. Once formed, $\Htwo$ is photodissociated by far-ultraviolet (FUV) photons in the Lyman--Werner bands ($h\nu = 11.2$--$13.6$~eV). Absorption in these bands excites the molecule to an electronic state, followed by radiative decay, a fraction of which leads to dissociation \citep{Stecher1967, Draine1996}. The competition between grain-surface formation and photodissociation regulates the atomic-to-molecular transition in photodissociation regions (PDRs) and throughout molecular clouds \citep{Tielens1985, Hollenbach1999}.

Although neither rate is measured directly, the two processes can be constrained through different observational diagnostics. The $\Htwo$ photodissociation rate is related to the intensity of fluorescent emission produced by FUV pumping of molecular hydrogen. Consequently, observed $\Htwo$ fluorescent line emission can be used to infer the integrated destruction rate along a line of sight \citep{Bialy2015a, Bialy2025}. The formation rate, in contrast, cannot be inferred from an analogous emission diagnostic. Instead, it can be estimated from the observed total and atomic hydrogen column densities through a relation between column density and the integrated $\Htwo$ formation rate. In particular, the effective formation-rate coefficient, $\Rneff$, describes the density-weighted formation rate integrated along a sightline, accounting for the unresolved density structure of the gas. Because the formation rate depends directly on the local density, this effective coefficient is sensitive to the distribution of physical conditions along the line of sight and must be calibrated using numerical simulations.

Analytic theories of the HI--$\Htwo$ transition provide an important foundation for understanding the dependence of molecular gas on its environment. These models describe the balance between $\Htwo$ formation and photodissociation in irradiated gas and show that the transition column density depends on the dimensionless parameter $\alpha G$\footnote{The $G$ in $\alpha G$ is distinct from $G_0$, which denotes the strength of the incident far-ultraviolet radiation field.}, which encodes the ratio of the unattenuated photodissociation rate to the $\Htwo$ formation rate \citep{Sternberg2014, Bialy2016, Bialy2017, Krumholz2008, Krumholz2009a, McKee2010}. The resulting atomic shielding column increases with the strength of the radiation field, although its precise dependence is determined by the value of $\alpha G$ and is not universally linear. These theoretical frameworks have been successfully applied to individual PDRs and observations of molecular gas in nearby and extragalactic systems \citep{Bialy2015b, Schruba2018, Sternberg2021, Ranjan2018, Bialy2017b, Syed2022, Park2023, Imara2016, Johnson2025}. However, they primarily characterize the equilibrium atomic-to-molecular transition and do not, by themselves, provide spatially resolved estimates of the integrated formation and destruction rates needed to assess the chemical state of individual regions within a cloud.

A complementary observational framework was developed by \citet{Bialy2025}, who demonstrated that combining $\Htwo$ fluorescent emission with measurements of the total and atomic hydrogen column densities can constrain the integrated $\Htwo$ formation and destruction rates along individual lines of sight. Using SILCC-Zoom hydrodynamical simulations \citep{Walch2015, Seifried2017}, they derived an analytical relation between the effective formation-rate coefficient, $\langle Rn \rangle_{\rm eff}$ (Equation~\ref{eqn:Rneff}), and the total hydrogen column density, $N$, of a power-law with normalization $k_0 = 2.0\times10^{-16}\rm \ s^{-1}$ and slope of $\alpha = 1.3$. This relation provides a way to infer the integrated formation rate from observable column densities and revealed that the effective formation-rate coefficient increases with column density rather than remaining constant. \citet{Burkhart2024} extended this framework by investigating the time evolution of $\Htwo$ formation and destruction rates and their connection to molecular cloud evolution and star formation efficiency.

An important limitation of the formation-rate calibration developed by \citet{Bialy2025} is that it was derived from a simulation with a specific set of environmental parameters. In particular, the relationship between $\langle Rn \rangle_{\rm eff}$ and $N$ may depend on the strength of the incident FUV radiation field, turbulent forcing, and cosmic-ray ionization rate (CRIR). 

The radiation field is especially important because it regulates the penetration of dissociating photons and the column density at which shielding becomes effective. In the ISM, the ambient FUV field varies substantially, from weakly irradiated regions far from massive stars to strongly irradiated environments near OB associations \citep{Mathis1983, Draine2011}. For nearby molecular clouds, its strength can also be difficult to constrain observationally because estimates depend on the adopted tracers, dust properties, and geometry of the illuminating sources.

A formation-rate prescription calibrated under a single set of conditions may therefore introduce systematic uncertainties when applied to clouds exposed to different environments. Determining how the column-density dependence of the formation rate responds to these environmental parameters is necessary to extend this observational framework to a broader range of the ISM.

\begin{figure*}[t]
 \centering
 \includegraphics[width = \linewidth]{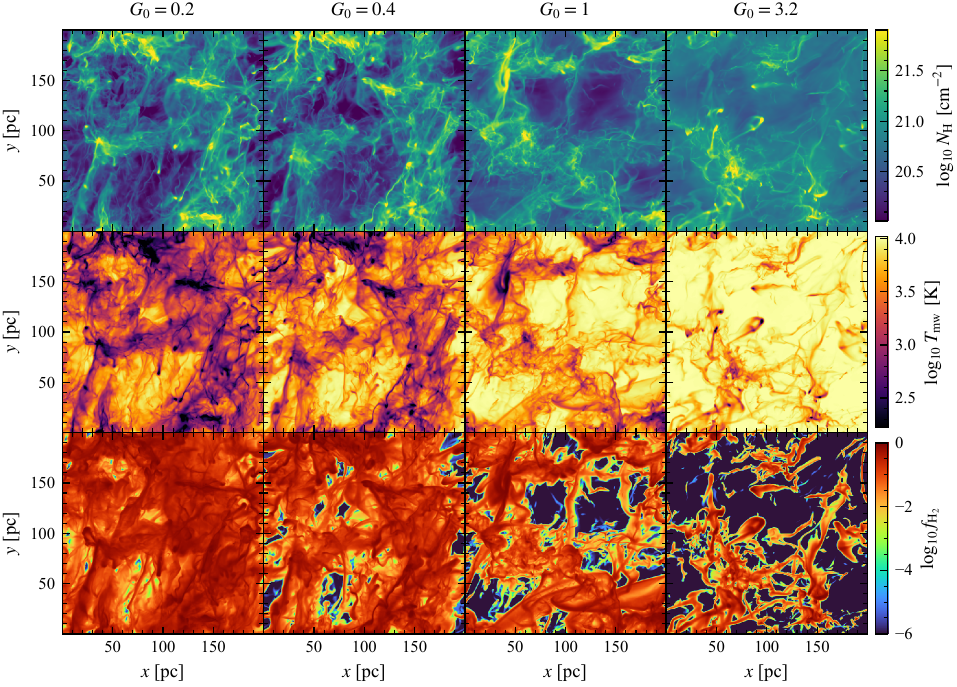}
 \caption{ Visual overview of the \textsc{ramses} simulations used throughout this work. From top to bottom we show projected total hydrogen column density, gas temperature, and molecular hydrogen fraction spanning $\Gz=0.2$--$3.2$. All simulations share identical initial conditions and differ only in the strength of the incident FUV radiation field. Increasing $\Gz$ suppresses the formation of cold dense gas and shifts efficient $\Htwo$ formation toward higher column densities.}
 \label{fig:simoverview}
\end{figure*}

In this work, we develop a radiation-dependent prescription for the effective $\Htwo$ formation rate as a function of total hydrogen column density. We use a suite of non-equilibrium \textsc{ramses} simulations of the multiphase ISM to examine the relationship between $\langle Rn \rangle_{\rm eff}$ and $N$ across a range of incident FUV radiation field strengths, from $\Gknot=0.2$ to $3.2$ in the adopted radiation-field units. We find that a single power law does not adequately describe the full column-density range. Instead, the relation exhibits two regimes: a low density regime and a high density regime, connected by a characteristic transition column density, $N_{\rm trans}$. We describe this behavior using a broken power law and find that the dominant dependence on the radiation field is captured by the shift in $N_{\rm trans}$. We further investigate the physical origin of this transition by examining the emergence of cold neutral medium (CNM) gas along lines of sight, and explore the sensitivity of $N_{\rm trans}$ to turbulent forcing and CRIR. Together, these results provide a reduced prescription for estimating the integrated formation rate under a range of environmental conditions.

We then test the resulting prescription against the simulated formation rates and apply it to observations of the Eos molecular cloud \citep{Burkhart2025}. For this application, we combine \ion{H}{1}~21~cm observations from the Galactic Arecibo L-Band Feed Array survey \citep[GALFA-HI]{Peek2018}, total hydrogen column densities inferred from \textit{Planck} dust emission \citep{PlanckXI2014}, and FUV constraints on $\Htwo$ photodissociation from ultraviolet observations. These data allow us to construct spatially resolved maps of the integrated $\Htwo$ formation and destruction rates and compare their relative contributions across the cloud. We examine how the inferred chemical state changes with the adopted radiation field and identify regions where formation and destruction are closer to balance.

This paper is organized as follows. In Section~\ref{sec:sims}, we describe the simulation suite and the calculation of the effective $\Htwo$ formation and destruction rates. In Section~\ref{sec:model}, we develop the broken power-law prescription relating the effective formation rate to total hydrogen column density and investigate the physical origin of the transition column density and its dependence on the radiation field, turbulent forcing, and CRIR. In Section~\ref{sec:validation}, we validate the resulting prescription against the simulated formation rates and compare it with previous models. In Section~\ref{sec:eos}, we apply the model to observations of the Eos molecular cloud \citep{Burkhart2025}. Finally, we discuss the implications and limitations of our results and summarize our conclusions in Section~\ref{sec:conclusions}.

\section{Simulations and Theoretical Model}
\label{sec:sims}
\subsection{\textsc{ramses} Simulation Suite}

\begin{table*}[t]
    \centering
    \begin{tabular}{|l|c|c|c|c|c|}
        \hline
        Quantity & Symbol & Unit & Radiation suite & Turbulence suite & CRIR suite \\
        \hline
        Box size & $L$ & pc & 200 & 200 & 200 \\
        Resolution & $R$ & & $512^3$ & $256^3$ & $128^3$ \\
        Mean density & $\bar{n}_{\rm H}$ & cm$^{-3}$ & 1.5 & 1.5 & 1.5 \\
        Metallicity & $Z$ & $Z_\odot$ & 1 & 1 & 1\\
        Magnetic field & $B_x$ & $\mu$G & 3.8 & 3.8 & 3.8 \\
        UV radiation field & $G_0$ & Mathis & 0.2, 0.4, 1.0, 3.2 & 1.0 & 1.0 \\
        Turbulence forcing strength & $F$ & kpc Myr$^{-2}$ & $10^4$ & $3\times10^3,\ 10^4,\ 3\times10^4$ & $10^4$ \\
        Cosmic-ray ionization rate & $\zeta/\zeta_\odot$ &  & 1 & 1 & 0.1, 1, 10, 100 \\
        \hline
    \end{tabular}
    \caption{Physical and numerical parameters of the three \textsc{ramses} simulation suites. The radiation suite varies the incident far-ultraviolet radiation field, $G_0$, while keeping the turbulence forcing and cosmic-ray ionization rate at their fiducial values. The turbulence suite varies the forcing parameter, $F$, while fixing $G_0=1$ and $\zeta/\zeta_\odot=1$ where $\zeta_\odot=2\times10^{-16}\ \rm s^{-1}$. The CRIR suite varies the cosmic-ray ionization rate, $\zeta$, while fixing $G_0=1$ and $F=10^4 \ \rm kpc\ Myr^{-2}$. All other physical and numerical parameters are held fixed across the suites.}
    \label{tab:sims}
\end{table*}

We analyze a suite of three-dimensional magnetohydrodynamic (MHD) simulations performed with the \textsc{ramses} code \citep{Teyssier2002, Fromang2006}. The simulations follow driven turbulence in a periodic box of side length $L_{\rm box}=200\ {\rm pc}$, discretized on a uniform Cartesian grid. The fiducial radiation-field suite has a resolution of $512^3$ cells, corresponding to a spatial resolution of $0.39\ {\rm pc}$. Additional simulations varying the turbulent forcing and cosmic-ray ionization rate are performed at a resolution of $256^3$ and $128^3$ cells, respectively. We assess the sensitivity of the inferred formation-rate relation and transition column density to numerical resolution by comparing simulations at $128^3$, $256^3$, and $512^3$ resolution; the results of this convergence study are presented in Appendix~\ref{appendix:resolution}.

The simulation boxes are externally illuminated from all sides by an isotropic far-ultraviolet (FUV) radiation field based on the standard interstellar radiation field of \citet{Mathis1983}. We parameterize the incident radiation intensity by $G_0$, where $G_0=1$ corresponds to the adopted Mathis reference field. The simulations also include an external cosmic-ray ionization rate, $\zeta$. We consider four radiation-field strengths, $G_0=0.2,\ 0.4,\ 1.0,$ and $3.2$, while keeping the other environmental parameters fixed.

The simulations evolve the thermal and chemical structure of the gas by solving for the relevant heating, cooling, and chemical processes on the fly. These include photoelectric and cosmic-ray heating, together with radiative cooling processes such as Lyman-$\alpha$ emission and fine-structure line cooling from species including [C\,II] and [O\,I]. The chemical network follows the non-equilibrium abundances of molecular hydrogen, ionized hydrogen, electrons, and polycyclic aromatic hydrocarbons (PAHs). Molecular hydrogen forms on dust grains and is photodissociated by FUV photons in the Lyman--Werner bands. The FUV radiation is attenuated through dust absorption and $\Htwo$ self-shielding. Together, these processes produce a multiphase neutral medium spanning warm atomic gas at temperatures of approximately $10^4\ {\rm K}$, cold atomic gas, and molecular gas in sufficiently dense and shielded regions.

The fiducial suite is designed to isolate the effect of the incident FUV radiation field on the thermal and chemical structure of the gas. We additionally analyze two parameter suites to assess the sensitivity of the formation-rate model to turbulent forcing and cosmic-ray ionization. In these simulations, the radiation field is fixed at the fiducial value, $G_0=1$, while either the turbulent forcing amplitude or the cosmic-ray ionization rate is varied. The turbulent forcing amplitudes are $F' =F/F_0=0.3,\ 1,$ and $3$ where $F_0 = 10^4 \ \rm kpc \ Myr^{-2}$ is the fiducial forcing. The cosmic-ray ionization rates are $\zeta'=\zeta/\zeta_0=0.1,\ 1,\ 10,$ and $100$, where $\zeta_0 = 2\times10^{-16} \ \rm s^{-1}$ is the fiducial ionization rate.

We analyze snapshots after the simulations have developed a statistically established multiphase structure. We identify the cold neutral medium (CNM) as gas with $T<300\ {\rm K}$. For each simulation, we construct sightlines through the simulation volume along the three Cartesian projection axes. Along each sightline, we calculate the total hydrogen column density and the integrated effective $\Htwo$ formation rate, as described below in Section~\ref{sub:rates}. This procedure allows us to examine how the formation rate varies with column density and environmental conditions without requiring an observational estimate of the local three-dimensional thermal structure.

\subsection{Effective $\Htwo$ Formation and Destruction Rates}
\label{sub:rates}

The formation of molecular hydrogen depends sensitively on the density structure of the ISM. In particular, the volumetric $\Htwo$ formation rate scales approximately as $j_F = R\,n\,n({\rm H})$, where $R$ is the grain-surface formation rate coefficient, $n$ is the total hydrogen volume density, and $n(H)$ is the atomic hydrogen volume density. Dense CNM structures can therefore dominate the total $\Htwo$ formation rate despite occupying only a modest fraction of the volume or projected column density \citep{Jura1974, Bialy2016}. As a result, estimates based solely on mean density or equilibrium assumptions may not recover the true non-equilibrium chemistry of turbulent molecular clouds \citep{Glover2007, GloverMacLow2007}.

Following \citet{Bialy2025}, we define an effective $\Htwo$ formation rate coefficient, $\Rneff$, that accounts for the density-weighted contribution of atomic gas along a line of sight:
\begin{equation}
    \langle Rn \rangle_{\rm eff}
    =
    \frac{\int (Rn)n({\rm H})\,{\rm d}s}
    {\int n({\rm H})\,{\rm d}s},
    \label{eqn:Rneff}
\end{equation}
where $s$ is the distance along the line of sight, and $R$ is the grain-surface formation rate coefficient \citep{LeBourlot2012, Valdivia2016}. In the simulations, we adopt the temperature-dependent prescription:
\begin{equation}
    R(T) =
    3\times10^{-17}
    \frac{(T/100\,{\rm K})^{1/2}}
    {1+(T/464\,{\rm K})^{3/2}}
    \ {\rm cm^3\,s^{-1}}.
    \label{eqn:R}
\end{equation}

The effective coefficient $\Rneff$ provides a model-based connection between the observed gas column densities and the $\Htwo$ formation rate. The corresponding line-of-sight-integrated formation rate expressed as a mass surface density per unit time is:
\begin{equation}
    \dot{\Sigma}_{\rm F}
    =
    \bar{m}\Rneff N({\rm H}),
    \label{eqn:SigmaF}
\end{equation}
where $N({\rm H})$ is the atomic hydrogen column density and $\bar{m}=2m_{\rm H}\times1.4=4.6\times10^{-24}\ {\rm g}$ is the adopted mass per $\Htwo$ molecule, including the contribution from helium for a cosmic abundance.

\begin{figure*}
    \centering
    \includegraphics[width=\linewidth]{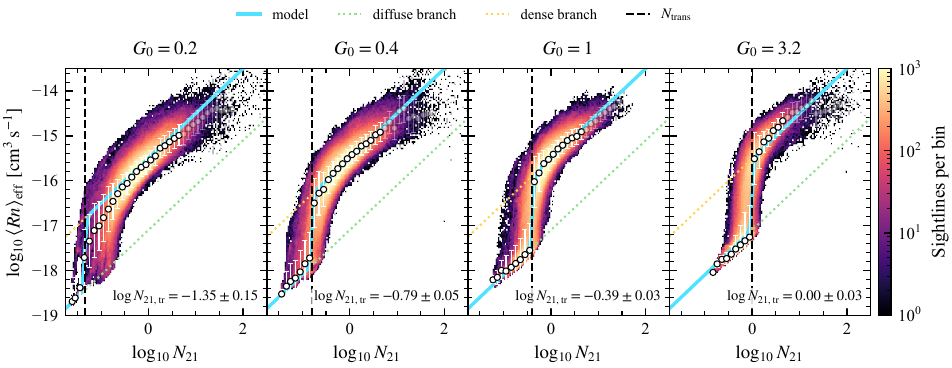}
    \caption{Effective $\Htwo$ formation rate ($\langle Rn\rangle_{\rm eff}$) as a function of normalized total hydrogen column density ($N_{21}\equiv N_{\rm H}/10^{21}\ {\rm cm}^{-2}$) for the four incident radiation fields. The color scale indicates the number of sightlines in each column density bin. The circles show the max of the formation rate probability distribution function in each bin, with error bars indicating the dispersion of the rates within that bin. The cyan curve shows the one-parameter model; the green and yellow dashed lines shows its WNM-dominated and CNM-dominated asymptotic branches, respectively. The red vertical dashed lines mark the fitted transition column densities ($\Ntrans$). The relation retains a similar overall form across the explored radiation fields, while $\Ntrans$ systematically shifts toward higher column densities as $\Gknot$ increases.}
    \label{fig:Rn-N21}
\end{figure*}

To measure the $\Rneff$--$N_{21}$ relation, we construct sightlines through each simulation along all three projection axes. For every sightline, we calculate the total hydrogen column density, $N_{21}$, and the corresponding effective formation rate, $\Rneff$, using Equation~\ref{eqn:Rneff}. We then bin the sightlines in intervals of $0.1$ dex in $\log N_{21}$. For bins containing more than 50 sightlines, we estimate the characteristic $\log\Rneff$ as the mode of its distribution. The standard deviation within each bin is used to characterize the spread. This procedure produces the two-dimensional distributions and characteristic trends shown in Figure~\ref{fig:Rn-N21}, which we use to fit the formation-rate--column-density relation for each radiation environment.

The $\Htwo$ destruction rate is estimated from the observed fluorescent emission produced by FUV pumping of molecular hydrogen. Because a fraction of these excitation events results in photodissociation, the total fluorescent intensity provides a measure of the line-of-sight-integrated H$2$ destruction rate. Following the prescription developed by \citet{Bialy2025}, we infer the integrated destruction surface density, $\dot{\Sigma}_{\rm D}^{\rm obs}$, from the total fluorescent line intensity, $\mathcal{I}_{\rm tot}$, with a correction for dust absorption of the emergent emission:
\begin{equation}
\begin{aligned}
    \dot{\Sigma}_D^{\rm obs}
    &= \frac{4\pi p_{\rm diss}\bar{m}}{1-p_{\rm diss}}
    \mathcal{I}_{\rm tot}
    \left(\frac{\tau_{\rm tot}}{1-e^{-\tau_{\rm tot}}}\right) \\
    &= 0.30\mathcal{I}_{5}
    \left(\frac{N_{21}}{1-e^{-1.9N_{21}}}\right)
    \ \rm M_\odot \ pc^{-2} \ Myr^{-1}.
    \label{eqn:dest}
\end{aligned}
\end{equation}

where $\mathcal{I}_{\rm tot}$ is the total photon intensity summed over all the $\Htwo$ FUV emission lines (photons cm$^{-2}$ s$^{-1}$ str$^{-1}$, $\tau_{\rm tot} = \sigma N$ is the dust optical depth at the Lyman-Werner (LW) band along the LOS, $\sigma$ is the dust absorption cross section per hydrogen nucleus, and N is the column density of hydrogen nuclei along the LOS. In the last equality, which we use for our spatial maps, we defined $\mathcal{I}_5\equiv \mathcal{I}_{\rm tot}/(10^5 \ \rm photons \ cm^{-2} \ s^{-1} \ str^{-1})$, and used $\sigma = 1.9\times10^{-21} \rm \ cm^2$ from \citet{Sternberg2014}. We adopt this prescription without modification throughout this work; its derivation and underlying assumptions are described in detail by \citet{Bialy2025}.

\section{A Model for the Integrated $\Htwo$ Formation Rate}
\label{sec:model}

\subsection{A Closed Formula for the $\dot{\Sigma}_F$-$N$ Relation}

We use the \textsc{ramses} simulations to construct an empirical relation between the effective $\Htwo$ formation rate, $\langle Rn\rangle_{\rm eff}$, and the total hydrogen column density, $N$. This relation captures the contribution of unresolved multiphase structure to the formation rate along a sightline, without requiring the individual thermal phases to be identified observationally.

To construct the relation, we cast sightlines through each simulation box and calculate the total hydrogen column density, $N$, and the corresponding effective formation rate, $\langle Rn\rangle_{\rm eff}$, along each sightline (Equation~\ref{eqn:Rneff}). We express the column density in normalized units, $N_{21} \equiv N/{10^{21}\ {\rm cm}^{-2}}$. We then bin the sightlines by $N_{21}$ and calculate the probability distribution of $\langle Rn\rangle_{\rm eff}$ in each bin. Repeating this procedure for each of the four incident radiation fields gives the two-dimensional distributions and modal formation-rate relations shown in Figure~\ref{fig:Rn-N21}.

We find that the effective formation coefficient follows two branches, separated by a sharp transition at $N_{\rm trans}$. The thermally unstable medium provides a connection between the diffuse WNM and dense CNM regimes, rather than requiring a separate power-law component. Consequently, we describe the effective formation rate using two asymptotic power laws joined by a smooth transition. The effective formation rate is then modeled as
\begin{equation}
    \left\langle Rn \right\rangle_{\rm eff}
    =
    (1-w)\,k_{\rm WNM}N_{21}^{\alpha_{\rm WNM}}
    +
    w\,k_{\rm CNM}N_{21}^{\alpha_{\rm CNM}},
    \label{eq:broken_powerlaw}
\end{equation}

where $k_{\rm WNM} = 7.9 \times10^{-18}\rm \ s^{-1}$ and $k_{\rm CNM} = 3.2\times10^{-16}\rm \ s^{-1}$ are the normalizations of the diffuse and dense branches, respectively, and $\alpha_{\rm WNM}$ and $\alpha_{\rm CNM}$ are their corresponding power-law slopes. The weighting function:
\begin{equation}
    w(N_{21}) =
    \frac{1}{2}
    \left[
    1+\tanh\left(
    \frac{\log_{10}N_{21}-\log_{10}N_{21,\rm trans}}
    {\delta}
    \right)
    \right],
    \label{eq:transition_weight}
\end{equation}
which smoothly interpolates between the two branches. Here, $N_{21,\rm trans}=N_{\rm trans}/(10^{21}\ {\rm cm}^{-2})$ is the normalized transition column density, and $\delta$ controls the width of the transition in logarithmic column density. At low column densities, $w\rightarrow 0$ and Equation~\ref{eq:broken_powerlaw} approaches the WNM branch. At high column densities, $w\rightarrow 1$ and the relation approaches the CNM branch. At $N_{\rm H}=N_{\rm trans}$, the weighting function is $w=1/2$. For our analysis, we implement this more complicated function with $\delta = 0.05$ to incorporate the sharp transition of the unstable neutral medium (UNM). We use this more complicated function for our analysis.

However, since the best-fit power-law slope is $\alpha=1$ in both regimes, the simplest form best for application to observations can be expressed as a piecewise function with a change in normalization:
\begin{equation}
    \langle Rn\rangle_{\rm eff}(N_{21}) =
    \begin{cases}
        k_{\rm WNM}N_{21}^\alpha, & N_{21}<N_{21,\rm trans},\\[4pt]
        k_{\rm CNM}N_{21}^\alpha, & N_{21}\geq N_{21,\rm trans},
    \end{cases}
    \label{eq:formation_model}
\end{equation}
where $N_{21,\rm trans}=N_{\rm trans}/(10^{21}\ {\rm cm}^{-2})$ and $\alpha = 1$. The higher normalization of the high-column-density branch reflects the increasing contribution of dense, cold gas to the sightline-integrated formation rate. Additionally, \citet{Bialy2025} found a single power law with a normalization of $k_0 = 2.0\times10^{-16}\rm \ s^{-1}$ and a slope of $\alpha = 1.3$ which is rough agreement with our CNM branch normalization and slope found with this simulation suite.

The resulting formation-rate surface density is
\begin{equation}
    \boxed{
    \dot{\Sigma}_{\rm F} =
    \bar{m}\,N(\mathrm{H})
    \begin{cases}
        k_{\rm WNM}N_{21}^\alpha, & N_{21}<N_{21,\rm trans},\\[4pt]
        k_{\rm CNM}N_{21}^\alpha, & N_{21}\geq N_{21,\rm trans}
    \end{cases}}
    \label{eq:formation_surface_density}
\end{equation}
where $\bar{m}$ is the adopted mass per $\Htwo$ molecule, including the contribution from helium, and $N(\mathrm{H})$ is the atomic hydrogen column density. The transition column density is the primary parameter controlling the environmental dependence of this relation. We also explored more flexible parameterizations in which the branch slopes and normalizations were allowed to vary between radiation environments. A comparison of these alternative fits and the rationale for adopting the reduced one-parameter prescription are provided in Appendix~\ref{appendix:fitting}.

The approximately linear scaling of the effective formation rate with hydrogen column density can be understood in terms of the underlying density dependence of $\Htwo$ formation. In predominantly atomic gas, the volumetric formation rate scales approximately as $(j_{\rm F}\propto n_{\rm H}^{2})$, reflecting the dependence on both the abundance of atomic hydrogen and the dust-grain population. Consequently, the effective formation rate, which is weighted by the atomic hydrogen density along the line of sight (Equation~\ref{eqn:Rneff}), depends on the mass-weighted mean density of the gas. For approximately uniform path lengths, this naturally produces a linear relationship between the effective formation rate and the hydrogen column density. This interpretation is consistent with the multiphase structure described by \citet{Bellomi2020}, who demonstrate that the integrated atomic column density is built up over relatively large-scale WNM and CNM structures, while $\Htwo$ formation is concentrated in smaller, denser CNM structures. Thus, the observed scaling may reflect the coupling between the accumulation of atomic gas and the density structure of the multiphase ISM.

\subsection{The Physical Origins for the $G_0$ Dependence}
\label{subsec:g0-dependence}

\begin{figure*}
    \centering
    \includegraphics[width=\linewidth]{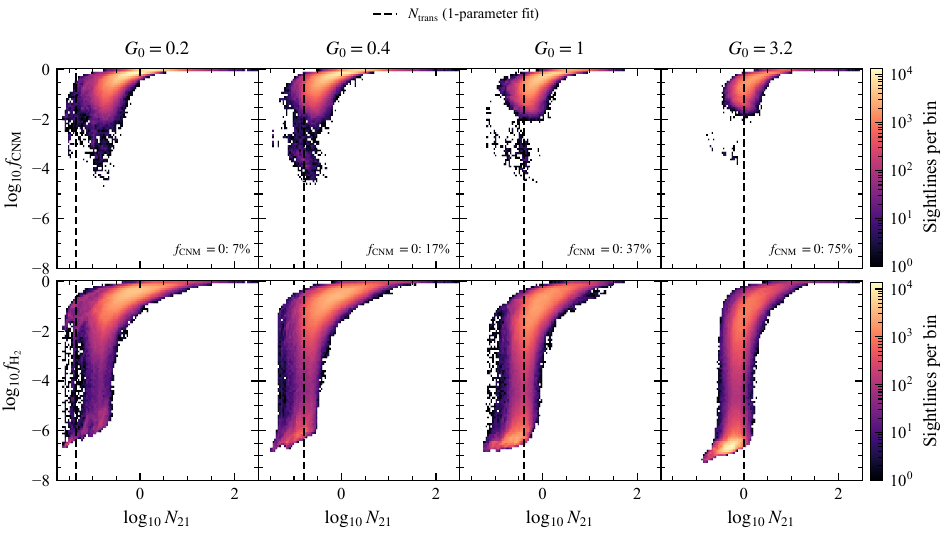}
    \caption{CNM mass fraction and molecular fraction as functions of normalized total hydrogen column density. The increase in both quantities toward higher columns shows that the transition in the formation rate relation can be associated with a growing contribution from cold gas.}
    \label{fig:fractions-vs-N21}
\end{figure*}

\subsubsection{The WNM-CNM Transition}
The two branches of the effective formation-rate relation are associated with differences in the thermal-phase composition of the gas. At low column densities, sightlines are more likely to be dominated by the warm neutral medium (WNM), whereas higher-column sightlines increasingly intersect cold neutral medium (CNM) structures. Because the local $\Htwo$ formation rate depends strongly on gas density, even a relatively small contribution from dense CNM can substantially increase the effective formation coefficient along a sightline.

We examine this connection in Figure~\ref{fig:fractions-vs-N21}, which shows the two-dimensional probability distributions of the CNM mass fraction and molecular fraction as functions of $N_{21}$ for each of the four radiation-field simulations. Both fractions generally increase toward higher column densities. In particular, the CNM mass fraction becomes increasingly significant over the same range of column densities in which the effective formation coefficient shifts toward its higher-normalization branch. The molecular fraction also increases over this range, consistent with the growing contribution of cold, dense gas to the molecular content of the sightlines.

This correspondence connects the empirical change in the formation-rate relation to the changing thermal-phase composition of the gas. It does not imply that $N_{\rm trans}$ is a sharp boundary between purely warm and cold gas, or that the CNM and molecular transitions are identical. Individual sightlines can contain mixtures of thermal phases, and a given total column density does not uniquely determine their internal density or temperature structure. Instead, the transition describes a statistical change in the contribution of cold gas to the sightline-integrated formation rate.

\subsubsection{Transition Column Density vs. $G_0$}

\begin{figure*}[t]
    \centering
    \includegraphics[width=\linewidth]{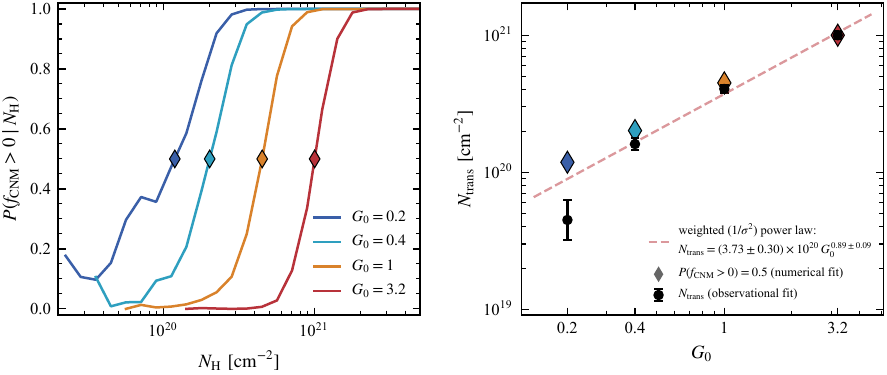}
    \caption{Left: Probability that a sightline contains any cold neutral medium, ($P(f_{\rm CNM}>0)$), as a function of total hydrogen column density for the four values of $\Gknot$. The points mark the column density at which this probability reaches 0.5. Right: Fitted transition column density, $\Ntrans$, as a function of $\Gknot$, with the inverse-variance weighted power-law fit compared to the probability points from the left panel.}
    \label{fig:CNM-Probability}
\end{figure*}

\begin{figure}[t]
    \centering
    \includegraphics[width=0.7\linewidth]{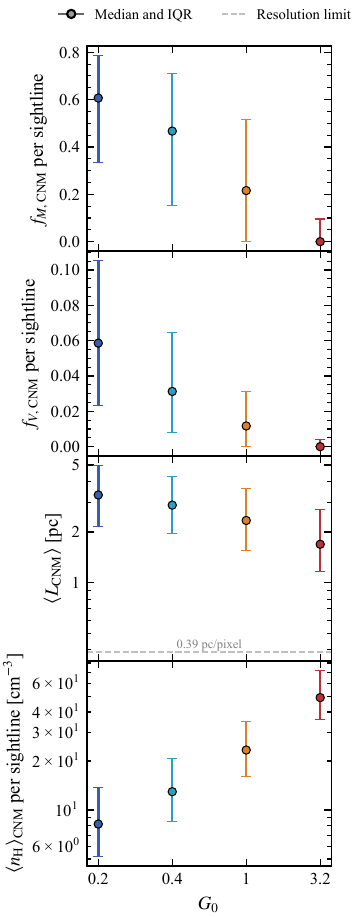}
    \caption{Cold neutral medium (CNM) properties as a function of the incident radiation field ($\Gknot$). From left to right, the panels show the CNM mass fraction ($f_{\rm M,CNM}$), CNM volume fraction ($f_{\rm V,CNM}$), characteristic structure length ($L_{\rm CNM}$), and CNM density ($n_{\rm CNM}$). Increasing $\Gknot$ reduces the fraction of gas in the CNM while increasing the characteristic density of the CNM that remains, indicating that stronger radiation confines cold gas to a smaller fraction of the volume.}
    \label{fig:CNM-Properties}
\end{figure}

To investigate the physical origin of $N_{\rm trans}$, we compare the fitted transition column density with the probability that a sightline contains CNM. We define this probability as $P(f_{\rm CNM}>0)$, where $f_{\rm CNM}$ is the CNM mass fraction along a sightline. The left panel of Figure~\ref{fig:CNM-Probability} shows this probability as a function of total hydrogen column density for each of the four radiation fields. For each simulation, we identify the column density at which the probability reaches 0.5. These values provide an independent statistical estimate of the column density at which CNM-bearing sightlines become common.

The probability-based transition columns lie near the fitted values of $N_{\rm trans}$ from the effective formation-rate relation. In Figure~\ref{fig:CNM-Probability}, we distinguish the probability-based measurements from the transition columns obtained by fitting the formation-rate relation. Their correspondence indicates that $N_{\rm trans}$ approximately marks the column-density scale at which a sightline has an equal probability of containing or not containing CNM. Below this scale, many sightlines contain no CNM; above it, intersections with cold gas become increasingly common. This provides a physical interpretation of the transition in terms of the emergence of the cold phase along sightlines.

The right panel of Figure~\ref{fig:CNM-Probability} shows the fitted transition column density as a function of the incident radiation field. The weighted power-law fit gives
\begin{equation}
\boxed{
    N_{\rm trans}
    = (3.73\pm0.30)\times10^{20}
    G_0^{0.89\pm0.09}\ {\rm cm}^{-2}.}
    \label{eq:Ntrans_G0}
\end{equation}
Thus, stronger radiation fields shift the transition toward higher total hydrogen column densities. The nearly linear scaling indicates that the radiation field is the principal environmental parameter controlling the location of the transition across the simulations considered here.

The CNM properties in Figure~\ref{fig:CNM-Properties} provide further context for this trend. As $G_0$ increases, both the CNM mass fraction and volume fraction decrease, while the characteristic density of the CNM increases. In other words, stronger radiation fields reduce the overall contribution of cold gas, while the CNM that remains is increasingly concentrated in denser structures. Consequently, a larger total column density is needed for a sightline to have a comparable probability of intersecting CNM. This provides a statistical explanation for the increase in $N_{\rm trans}$ with $G_0$.

The dependence of the thermal-phase structure on the radiation field is connected to the thermal balance and thermal instability of the neutral ISM. Changes in the heating rate shift the conditions under which gas can occupy the cold and warm stable phases, affecting the density and abundance of CNM. The resulting change in the incidence of CNM along sightlines is reflected in the transition column density. This interpretation is consistent with studies of the response of the thermal phase transition to the radiation field, including the work of \citet{Bellomi2020}. The agreement in physical interpretation supports viewing $N_{\rm trans}$ primarily as a tracer of the changing WNM-to-CNM phase structure, rather than as a universal shielding threshold for $\Htwo$.

Taken together, these results establish a statistical connection between the radiation field, the occurrence of CNM along sightlines, and the transition in the effective formation-rate relation. The empirical scaling in Equation~\ref{eq:Ntrans_G0} therefore provides a practical way to incorporate the leading radiation dependence into the formation-rate model.

\subsection{Secondary Dependencies: Turbulence and Cosmic Rays}

\begin{figure*}
    \centering
    \includegraphics[width=\linewidth]{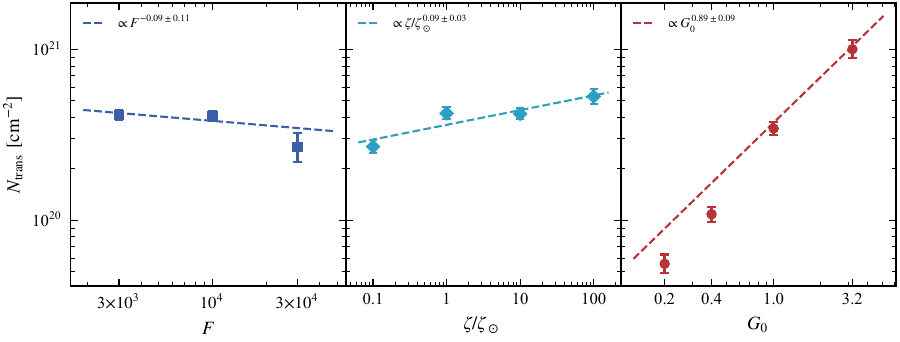}
    \caption{Left: Transition column density ($\Ntrans$) as a function of turbulent forcing parameter (F) for $\Gknot = 1$, $256^3$ simulation suite. Middle: $\Ntrans$ as a function of cosmic-ray ionization rate ($\zeta/\zeta_\odot$) for the $\Gknot =1$, $128^3$ CRIR suite. Right: $\Ntrans$ as a function of the strength of the incident FUV field $\Gknot$ for the $512^3$ suite. Solid curves show the fitted power law relations, with the fitted exponents and uncertainties indicated in the panels.}
    \label{fig:Ntrans-turb-zeta}
\end{figure*}

Although the incident radiation field produces the strongest variation in $N_{\rm trans}$ among the parameters explored, the transition may also depend on the dynamical and chemical conditions of the gas. We therefore examine additional simulation suites in which we vary the turbulent forcing parameter $F = 3\times10^3,\ 10^4\ \rm and \ 3\times10^4 \ kpc \ Myr^{-2}$ and the cosmic-ray ionization rate $\zeta/\zeta_{\odot} = 0.1, 1, 10, \rm \ and\ 100 \ s^{-1}$ (which far exceeds the expected variation in the Milky Way CRIR), while holding the other simulation parameters fixed. In both suites, the incident radiation field is fixed at the fiducial value, $G_0=1$. 

Figure~\ref{fig:Ntrans-turb-zeta} shows the fitted transition column density as a function of turbulent forcing and cosmic-ray ionization rate. Both parameters produce systematic but comparatively weak shifts in the transition. Power-law fits to the explored simulation suites give
\begin{equation}
    N_{\rm trans}\propto (F')^{-0.09},
    \qquad
    N_{\rm trans}\propto (\zeta')^{0.09}.
    \label{eq:ntrans-secondary}
\end{equation}

Across the ranges considered, changing the radiation field produces a substantially larger shift in the transition column density than changing either turbulent forcing or cosmic-ray ionization. The weak dependence on turbulent forcing is consistent with the limited influence of turbulence on the thermal phase transition found by \citet{Bellomi2020}. Thus, while the dynamical and chemical conditions can modify the location of the transition, the incident radiation field remains the dominant dependence in the simulation suites considered here.

These results support a reduced description in which $N_{\rm trans}$ is the principal environmental parameter controlling shifts in the effective formation-rate relation. The detailed formation-rate relations, fitted transition columns, and associated gas-structure diagnostics for the turbulence and CRIR suites are presented in Appendix~\ref{app:CRIR-turb}. For applications to observations, constraining the local radiation field is therefore particularly important, while variations in turbulence and cosmic-ray ionization introduce smaller corrections over the ranges explored.

\section{Model Validation}
\label{sec:validation}

We evaluate the performance of the radiation-dependent formation-rate model by comparing its predictions with the $\Htwo$ formation rates calculated directly from the non-equilibrium chemical network in the \textsc{ramses} simulations. We consider both the spatial distribution and the integrated formation rate, and compare our prescription with the single environment calibration of \citet{Bialy2025}. Together, these tests assess whether the reduced model captures the overall formation budget, reproduces the spatial variation, and improves the recovery of formation rates across different radiation environments.

\subsection{Spatially Resolved Model Performance}

\begin{figure*}
    \centering
    \includegraphics[width=\linewidth]{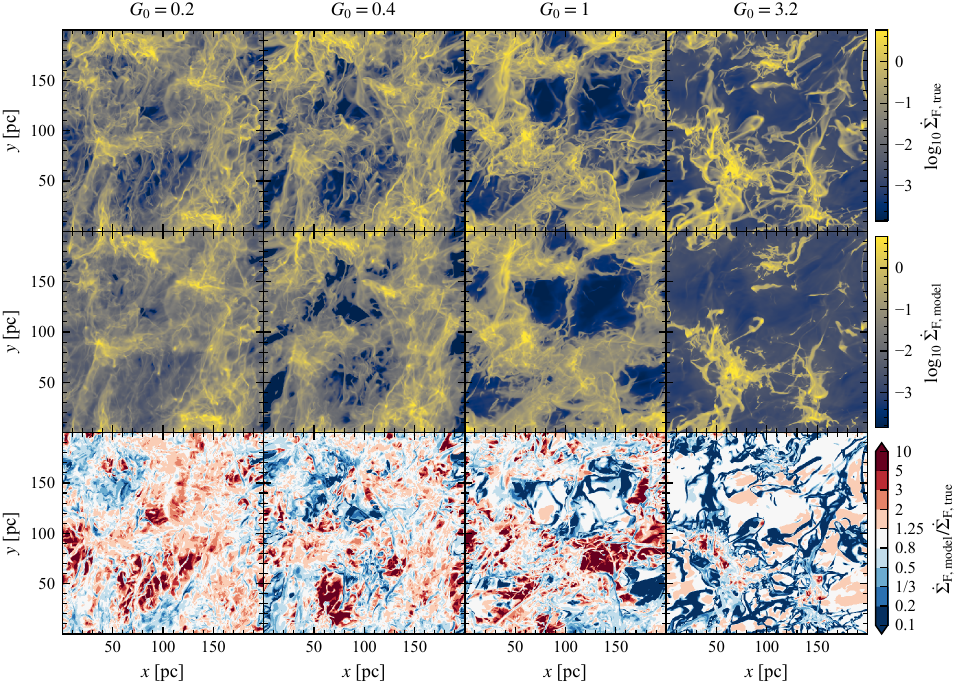}
    \caption{Comparison of the true and model-inferred $\Htwo$ formation rate surface densities projected along the z-axis for the four incident radiation fields. The top row shows the true formation rate surface density ($\dot{\Sigma}_{\rm F, true}$) calculated directly from the non-equilibrium chemical network. The middle row shows the rate ($\dot{\Sigma}_{\rm F, model}$) inferred by applying the one-parameter model to the corresponding total hydrogen column density map. The bottom row shows the ratio $\dot{\Sigma}_{\rm F, model}/\dot{\Sigma}_{\rm F, true}$ where unity indicates exact agreement, values below unity indicate underestimation, and values above indicate overestimation.}
    \label{fig:spatial-maps}
\end{figure*}

Figure~\ref{fig:spatial-maps} compares the true $\Htwo$ formation-rate surface density with the value inferred from our radiation-dependent model for each of the four incident radiation fields. The true formation rate is calculated directly from the simulated chemical network and integrated along each line of sight. The model-inferred rate is obtained by applying the reduced prescription to the corresponding projected total hydrogen column density map.

The model reproduces the broad spatial distribution of $\Htwo$ formation across the simulated radiation environments. In particular, it recovers regions of enhanced formation associated with high column density structures, as well as the lower formation rates characteristic of WNM-dominated sightlines. However, the ratio of the inferred to true formation rate maps reveals local discrepancies that are not captured by the overall agreement in the spatial distributions.

These differences reflect a limitation of describing the effective formation rate primarily in terms of total column density. Sightlines with similar total columns can contain different density and temperature structures, resulting in different true formation rates. This is particular relevant around the transition between the WNM-dominated and CNM-dominated regimes, where the gas can contain a mixture of thermal phases and the effective formation rate changes rapidly with column density. Consequently, the model captures the dominant column-density dependence but cannot recover all of the sightline-to-sightline variation associated with the unresolved three-dimensional gas structure.

\subsection{Recovery of the Integrated Formation Rate}

\begin{table*}
\centering
\begin{tabular}{|c c c c c|}
\hline
$G_0$ &
$\dot{M}_{F,\mathrm{true}}$ &
$\dot{M}_{F,\mathrm{model}}$ (x,y,z) &
$\Delta_F$ (x,y,z) [\%] &
$\langle\Delta_F\rangle$ [\%] \\
\hline
0.2 & 0.69 & (0.71, 0.73, 0.68) & (2, 5, 2) & 3 \\
0.4 & 0.84 & (0.73, 0.91, 0.74) & (14, 8, 12) & 11 \\
1.0 & 1.09 & (0.98, 1.01, 0.91) & (10, 7, 16) & 11 \\
3.2 & 0.92 & (0.69, 0.72, 0.57) & (25, 22, 38) & 28 \\
\hline
\end{tabular}
\caption{Comparison of the true integrated H$_2$ formation rate with rates inferred from the radiation-dependent prescription for projections along the three Cartesian axes. The final column gives the mean absolute fractional difference across the three
projections.}
\label{tab:int_rates}
\end{table*}

Next, we evaluate whether the model recovers the total $\Htwo$ formation rate integrated over the simulation volume. Table~\ref{tab:int_rates} compares the true formation rate with the values from projected column density maps along each of the three Cartesian axes.

The agreement depends on the incident radiation field. For $G_0=0.2$, the model recovers the integrated rate to within approximately 2-5\% across the three projections. The differences increase to 8-14\% for $G_0=0.4$ and 7-16\% for $G_0=1$. At the highest radiation field, $G_0=3.2$, the model underestimates the true integrated formation rate in all three projections, with absolute differences of approximately 22-38\%. Thus, despite the increasing discrepancies at the highest radiation field, the model recovers the integrated formation budget to within 40\% across the full suite. At sufficiently high values of $\Gknot$, the error may be reduced by including a slight $\Gknot$ dependence to the CNM-dominated branch normalization of $k_{\rm CNM}\propto \Gknot^{0.12 \pm 0.05}$ which can be seen in the fits from Appendix~\ref{appendix:fitting} Figure~\ref{fig:fiducial-fits}.

The variation in model performance across the radiation-field suite may partly reflect differences in the thermal phase distribution of gas. The effective formation rate prescription is calibrated using a transition column density, $\Ntrans$, that separates sightlines dominated by WNM from those containing CNM. However, this transition becomes more difficult to constrain when either phase occupies only a small fraction of the simulated volume. At the lowest and highest radiation fields, the relative scarcity of one of these phases may therefore weaken the statistical calibration identification of $\Ntrans$, making the resulting calibration more sensitive to the distribution of individual sightlines.

The contribution of thermally unstable medium (UNM) may introduce an additional source of uncertainty. Because the model approximates the effective formation rate relation using two branches, it does not explicitly account for the intermediate thermodynamic conditions of the UNM. Sightlines containing a substantial contribution from this gas may therefore exhibit formation rates that are not fully representative by either branch.

The variation among projections also demonstrates the influence of viewing geometry. Although each projection samples the same underlying three-dimensional simulation, the resulting column density maps combine the gas structure along different sightlines. Differences in the distribution of thermal phases along these sightlines affect the formation rates inferred from the projected maps and produce variations in the integrated estimates. This is an important consideration for observational applications, where the three-dimensional gas distribution and its thermal phase structure are not directly accessible.

Together, these comparisons demonstrate that the model provides a reasonable estimate of the overall formation budget, while local and integrated discrepancies remain due to the complexity of the underlying gas structure. In particular, the two-branch prescription provides a simplified description of a multiphase medium, and its accuracy may depend on how clearly the WNM- and CNM-dominated populations are separated in a given radiation environment. 

\subsection{Comparison with Previous Results}

\begin{figure*}[t]
    \centering
    \includegraphics[width=\linewidth]{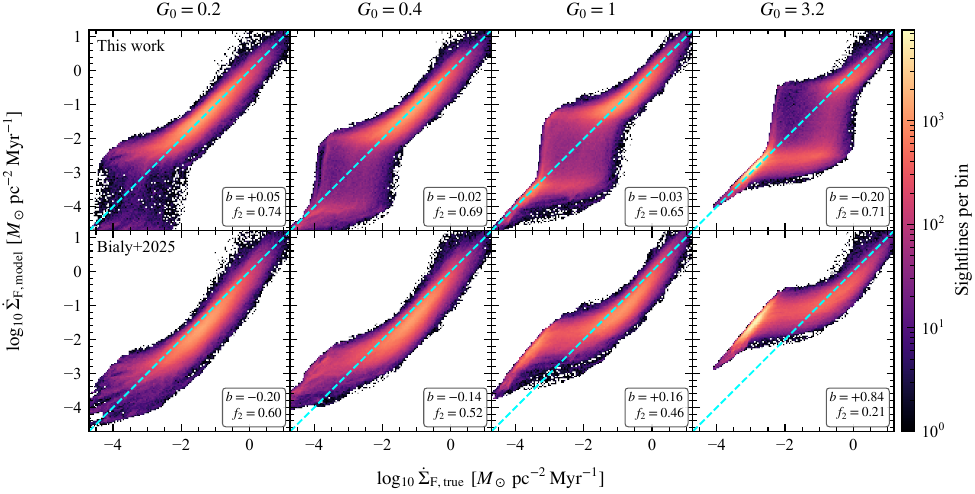}
    \caption{Comparison of predicted and true $\Htwo$ formation rate surface densities for the radiation-dependent one-parameter model developed in this work (top row) and the single-radiation field calibration of \citet{Bialy2025} (bottom row). Each panel reports the logarithmic bias (b), the fraction of sightlines for which the inferred rates agree with the true rates to within a factor of two ($f_2$), and the one-to-one line in cyan. The radiation-dependent model reduces systematic bias across the radiation fields relative to the single-field calibration, particularly at the lowest and highest $\Gknot$.}
    \label{fig:bialy-comparison}
\end{figure*}

Finally, we compare our radiation-dependent prescription with the single environment formation rate calibration developed by \citet{Bialy2025}. Their relation was calibrated using a simulation with a fixed incident radiation field, CRIR, and turbulence parameters, whereas our model explicitly accounts for changes in the environment through the transition column density. This comparison therefore tests the importance of including radiation field dependence when applying an effective formation rate relation across different environments.

Figure~\ref{fig:bialy-comparison} compares the predicted and true formation rate surface densities for both prescriptions. For each radiation field, we report the logarithmic bias ($b$) and the fraction of sightlines for which the inferred rate agrees with the true rate within a factor of two ($f_2$). The radiation-dependent model exhibits relatively small biases across the four environments, with $b=0.05,\ -0.02,\ -0.03,\ \rm and\ -0.20$ for $G_0=0.2,\ 0.4,\ 1.0, \ \rm and\ 3.2$, respectively. The corresponding fractions of sightlines recovered within a factor of two are $f_2=0.74,\ 0.69,\ 0.65,\ \rm and \ 0.71$.

By comparison, the \citet{Bialy2025} calibration exhibits a stronger systematic bias as the radiation environment departs from its calibration conditions. Its reported logarithmic biases are $-0.20,\  -0.14,\ 0.16,\ \rm and\ 0.84$, while the fraction of sightlines recovered within a factor of two decreases from $0.60$ at $G_0=0.2$ to $0.21$ at $G_0=3.2$. The largest discrepancy occurs in the strongest radiation field, where the fixed-field prescription substantially over-predicts the formation rate. In contrast, our model maintains a more consistent level of agreement across the suite of radiation-field strengths.

Neither prescription recovers every local variation in the simulated formation rate, since the total column density does not uniquely specify the underlying multiphase structure. Nevertheless, the comparison demonstrates that including the radiation dependence of $\Ntrans$ improves the environments explored here, while retaining a compact form that can be easily applied to observational column density maps.

\section{Application to the Eos Molecular Cloud}
\label{sec:eos}

\begin{figure*}
    \centering
    \includegraphics[width=\linewidth]{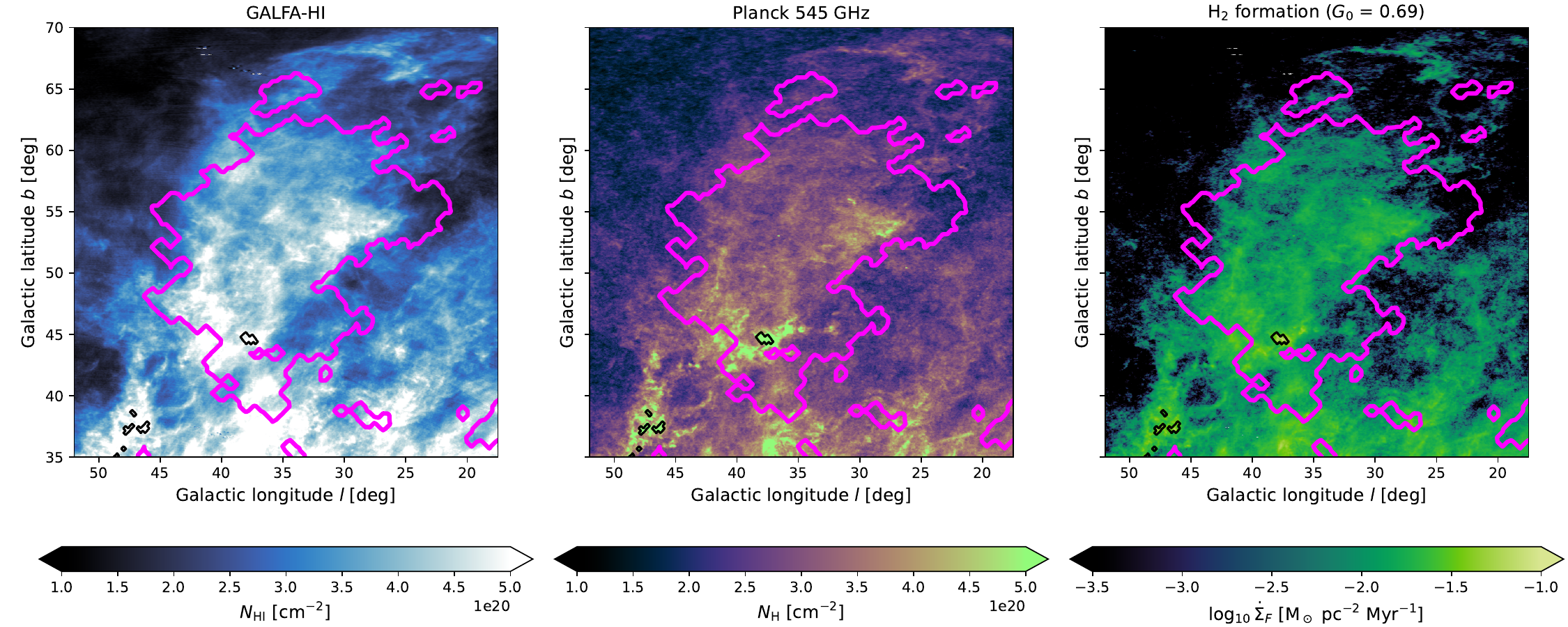}
    \caption{Native-resolution hydrogen column-density and H$2$ formation-rate maps across the Eos molecular cloud. From left to right: atomic hydrogen column density from GALFA-HI, total hydrogen column density derived from the Planck 545 GHz dust intensity, and the resulting $\Htwo$ formation rate calculated using the radiation-dependent formation prescription with $G_0=0.69$. The formation rate is evaluated at the native column-density resolution prior to smoothing to the effective FIMS/SPEAR resolution. The magenta contour delineates the adopted Eos cloud boundary, defined by the 10\% contour of the FIMS/SPEAR fluorescent-to-continuum intensity ratio \citep{Burkhart2025}, while the black contours indicate the CO-bright MBM~40 region \citep{Dame2022}.}
    \label{fig:Eos_native}
\end{figure*}

Having calibrated and validated the radiation-dependent $\Htwo$ formation rate model, we apply it to observations of the Eos molecular cloud \citep{Burkhart2025, Karoly2025, Saxena2025}. Eos is a nearby, predominantly CO-dark molecular cloud located approximately 94--130 pc from the Sun, along the boundary of the Local Bubble. It was identified through its spatially extended FUV fluorescent emission from molecular hydrogen, providing a direct tracer of molecular gas that is largely invisible to CO surveys. Three-dimensional dust reconstructions reveal a single, distinct cloud along these lines of sight. On the sky it spans $l\approx25^\circ$--$45^\circ$ and $b\approx40^\circ$--$63^\circ$; its three-dimensional dust boundary corresponds to an equal-volume radius of 25.5~pc \citep{Burkhart2025}.

The cloud has an estimated total mass of $\sim5.5\times10^3\ \rm M_\odot$, of which $3.4\times10^3\ \rm M_\odot$ is molecular hydrogen \citep{Burkhart2025}. In contrast, high-latitude CO emission traces only $\sim20$--$40\ \rm M_\odot$ of CO-bright molecular gas, almost all of it in the small core MBM~40. Thus, the vast majority of the molecular material is CO-dark. Its proximity, low mean density and isolation along the line of sight make Eos a useful environment for investigating molecular gas processing in the diffuse, predominantly CO-dark ISM.

Here, we extend the analysis of \citet{Burkhart2025} by applying our radiation-dependent formation prescription to spatially resolved observations of Eos. Rather than estimating formation and destruction from representative cloud-averaged conditions, we construct maps of both rates and evaluate their relative importance across the cloud. This allows us to investigate how the molecular lifecycle varies spatially and to assess whether localized structures, particularly MBM~40, exhibit conditions closer to formation--destruction equilibrium. 

\subsection{Observational Data and Model Implementation}

We construct maps of the $\Htwo$ formation and destruction rates across Eos from four datasets: FUV $\Htwo$ fluorescence from FIMS/SPEAR, atomic hydrogen column densities from GALFA-HI, dust-based total column densities from \textit{Planck}, and the local interstellar radiation field from LightCube. The column-density conversions follow the methodology of \citet{Burkhart2025}, allowing us to compare our results directly with their estimates while applying our updated formation prescription.

\subsubsection{Molecular Hydrogen Emission: FIMS/SPEAR}
The Far-ultraviolet IMaging Spectrograph (FIMS), also known as SPEAR, was a dual-channel FUV spectrograph on board the Korean STSAT-1 satellite \citep{Edelstein2006}. It covered 900--1150~\AA\ and 1350--1740~\AA\ with a spectral resolution of $\lambda/\Delta\lambda\sim550$ and an instrumental imaging resolution of $\sim5$--$10'$. 

We use the publicly available all-sky maps from \citet{Jo2017}, which provide the detected H$2$ fluorescent intensity, $\mathcal{I}{\rm det}$, and the FUV continuum intensity, $\mathcal{I}{\rm FUV}$. The maps are pixelized at HEALPix $N{\rm side}=64$, corresponding to approximately $55'$ pixels, and adaptively smoothed to achieve a signal-to-noise ratio of at least 15 per spectral bin. Consequently, the effective spatial resolution varies across the sky and is determined by the adaptive smoothing rather than the instrumental resolution.

The fluorescent emission arises from $\Htwo$ excited by Lyman--Werner photons and so traces molecular gas at the irradiated surfaces of clouds, including CO-dark gas. FIMS/SPEAR records only a fraction $\eta$ of the total fluorescent intensity; following \citet{Burkhart2025} we use $\mathcal{I}_{\rm tot}=\mathcal{I}_{\rm det}/\eta$ with $\eta=(8.96\pm2.11)\times10^{-2}$ for Eos. We adopt the on-sky boundary of Eos defined by \citet{Burkhart2025}, the contour $\mathcal{I}_{\rm det}/\mathcal{I}_{\rm FUV}=10\%$, and restrict all averages to it.

Toward Eos, the FIMS/SPEAR smoothing radii range from approximately $6^\circ$ to $9^\circ$, with a median of $7^\circ$. At the cloud distance, these correspond to spatial scales of approximately 10--15 pc. This relatively coarse resolution is an important consideration when comparing the fluorescent emission with the higher-resolution column-density maps.

\subsubsection{Atomic and Total Hydrogen Column Densities}

Atomic hydrogen column densities are obtained from the second data release of the Galactic Arecibo L-Band Feed Array (GALFA-HI DR2; \citealt{Peek2018}). We use the stray-radiation-corrected column-density map integrated over $-90 < v_{\rm LSR} < +90$ km s$^{-1}$, which has an angular resolution of $4'$.

To construct the total hydrogen column density, we use the \textit{Planck} 545 GHz dust intensity map, following the conversion adopted by \citet{Burkhart2025}. Assuming optically thin dust emission at a single temperature of $T_{\rm d}=10$ K, a dust opacity of $\kappa_{545}=4.73\ \rm cm^2,g^{-1}$, a gas-to-dust ratio of 100, and a mass of $1.4m_{\rm p}$ per hydrogen nucleus, we derive $N_{\rm H}$ from the observed dust intensity. The resulting map has an angular resolution of approximately $4.83'$.

The two column-density maps serve different purposes in our formation prescription, illustrated in Figure~\ref{fig:Eos_native}. The total hydrogen column, $N_{\rm H}$, determines the normalized column density and the transition between the WNM- and CNM-dominated formation regimes, while $N_{\rm HI}$ enters the rate prefactor. Specifically, the formation rate depends on the product of the atomic column and the total-column-dependent formation coefficient. This distinction is important because the molecular fraction is not negligible in the densest regions of Eos.

\begin{figure*}
    \centering
    \includegraphics[width=\linewidth]{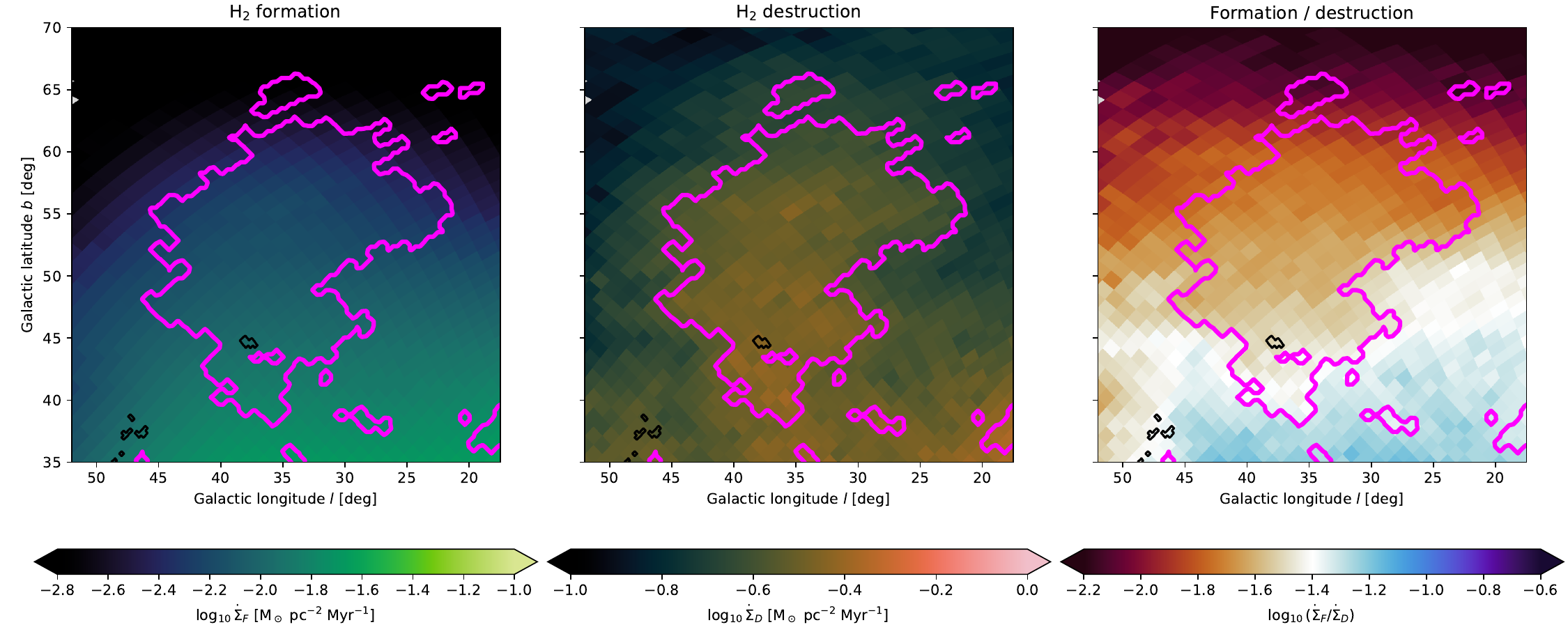}
    \caption{$\Htwo$ formation, destruction, and their ratio across Eos after matching the maps to the effective FIMS/SPEAR spatial resolution. From left to right: $\Htwo$ formation rate, $\Htwo$ destruction rate, and the formation-to-destruction ratio, $\dot{\Sigma}_{\rm F}/\dot{\Sigma}_{\rm D}$. The native-resolution formation map and total hydrogen column-density map are spatially smoothed using Gaussian kernels corresponding to the adaptive FIMS/SPEAR smoothing radii before calculating the destruction rate and rate ratio. The magenta contour outlines the adopted Eos cloud boundary \citep{Burkhart2025}, and the black contours indicate the CO-bright MBM 40 region \citep{Dame2022}.}
    \label{fig:Eos_FIMS}
\end{figure*}

\subsubsection{Interstellar Radiation Field: LightCube}
The local radiation field sets the transition column density in our formation prescription. We obtain the interstellar radiation field from LightCube \citep{Bish2026}, a three-dimensional reconstruction of the radiation field between ($912$--$2000$~\AA) on a 1~pc grid.  

LightCube provides the radiation field in units of the Draine interstellar radiation field, whereas our formation model is calibrated using Mathis units. We therefore convert according to $G_0^{\rm Draine}(\frac{1.69}{1.14})$.

We calculate the cloud-averaged radiation field by selecting voxels between 94 and 136 pc whose projected positions fall within the adopted Eos boundary. The average is weighted by the three-dimensional dust density from \citet{Edenhofer2024}, used as a proxy for the gas-mass distribution. This yields $\langle G_0\rangle = 0.69$.

LightCube does not provide individual uncertainties for each voxel. We therefore characterize the variation in the radiation field using its dust-weighted distribution throughout the cloud. The resulting standard deviation is approximately 0.09, with the 16th--84th percentile range spanning $G_0=0.61$--$0.77$. The variation between sightline-averaged values is smaller, approximately $\pm0.05$.

For the adopted mean radiation field, the formation model predicts a transition column density of $3.728\times10^{20}G_0^{0.887} \approx 2.7\times10^{20}\ \rm cm^{-2}$. This transition separates the WNM- and CNM-dominated formation regimes and provides the radiation-dependent threshold used to construct the formation map.

\subsubsection{Map Construction and Resolution}

The input datasets have substantially different spatial resolutions: GALFA-HI has a $4'$ beam, \textit{Planck} has an effective resolution of approximately $4.83'$, and the FIMS/SPEAR fluorescent emission map is adaptively smoothed over several degrees. We first bring the GALFA-HI map to the \textit{Planck} resolution by applying a Gaussian convolution with a FWHM of $2.71'$. This produces matched column-density maps at an effective resolution of $4.83'$.

We then evaluate the formation rate at this native column-density resolution, shown in Figure~\ref{fig:Eos_native}. The formation prescription is nonlinear in the total column density because of its dependence on the transition between the WNM and CNM regimes. Consequently, the formation rate is calculated before spatial smoothing rather than evaluating the prescription using an already-smoothed column-density map.

To compare formation with the FIMS/SPEAR destruction map, we subsequently bring all quantities to the effective FIMS/SPEAR resolution. We use the adaptive smoothing radii provided with the FIMS/SPEAR data and apply a Gaussian kernel with ${\rm FWHM}=2r_p$, where $r_p$ is the smoothing radius of FIMS/SPEAR pixel $p$. The kernel is truncated at $3\sigma$. We apply this same spatial weighting to the native-resolution formation map and total hydrogen column-density map. The destruction rate is then calculated using the smoothed total column and the observed fluorescent intensity.

This procedure ensures that the formation and destruction rates are evaluated over consistent spatial scales which can be seen in Figure~\ref{fig:Eos_FIMS}. Without this matching, the high-resolution formation map would retain small-scale structure that is unresolved in the fluorescent emission, potentially producing an artificially enhanced formation-to-destruction ratio. We therefore use the native-resolution maps to examine the spatial distribution of formation and the matched-resolution maps to evaluate the relative importance of formation and destruction.

\subsection{Formation and Destruction across Eos}
Figure~\ref{fig:Eos_native} shows the native-resolution hydrogen column-density and formation-rate maps across Eos. The total column derived from \textit{Planck} highlights the denser structures within the cloud, particularly MBM~40, whereas the GALFA-HI map traces the more extended atomic component. The resulting formation map reflects the combined dependence on the atomic and total hydrogen columns, with enhanced formation in regions that cross the radiation-dependent transition column and enter the CNM-dominated regime.

Figure~\ref{fig:Eos_FIMS} presents the formation rate, destruction rate, and their ratio after matching all quantities to the effective FIMS/SPEAR resolution. The adopted Eos boundary contains 231 FIMS pixels, corresponding to a projected area of approximately ($522\ \rm pc^2$) at a distance of 94 pc. We adopt a dust-weighted mean radiation field of ($G_0=0.69$), with a 16th--84th percentile range of (0.61)--(0.77), and a FIMS/SPEAR detection efficiency of ($\eta=0.0896$).

At this resolution, the rates vary relatively smoothly across the cloud because each measurement averages over a large physical area. Nevertheless, destruction consistently exceeds formation throughout the Eos boundary. The cloud-averaged formation and destruction rates are $\langle\dot{\Sigma}_{\rm F}\rangle = 0.0153\ \rm M_\odot\ pc^{-2}\ Myr^{-1}$, and $\langle\dot{\Sigma}_{\rm D}\rangle = 0.304 \ \rm M_\odot,pc^{-2},Myr^{-1}$.

The mean of the individual pixel-by-pixel formation-to-destruction ratios is $\left\langle\frac{\dot{\Sigma}{\rm F}}
{\dot{\Sigma}{\rm D}}\right\rangle = 0.0488$. The median pixel-by-pixel ratio is 0.0465. The spatial distribution has a standard deviation of 0.014 and a 16th--84th percentile range of 0.0353--0.0633. The ratio of the mean rates is $\frac{\langle\dot{\Sigma}{\rm F}\rangle}
{\langle\dot{\Sigma}{\rm D}\rangle}=0.0502$.

Using the projected area corresponding to the 25 pc equal-volume radius from \citet{Burkhart2025} gives $\dot{M}_{\rm F} = 30 \ \rm M_\odot \ Myr^{-1}$, and $\dot{M}_{\rm D} = 598 \ \rm M_\odot\ Myr^{-1}$. Using these cloud-wide rates, the net molecular destruction timescale is $t_{\rm dest} = \frac{M_{\rm H_2}} {\dot{M}_{\rm D}-\dot{M}_{\rm F}}$, where $M_{\rm H_2}=3.4\times10^3\ \rm M_\odot$ is the estimated molecular mass of Eos. We obtain $t_{\rm dest}=5.99\ \rm Myr$.

This timescale indicates that Eos is undergoing net molecular destruction on a timescale of approximately 6 Myr. The large difference between the formation and destruction rates means that ongoing molecular formation is insufficient to replenish the gas being dissociated. Together with the quasi-Jeans-supported nature of the cloud, these results support the interpretation of Eos as a dispersing molecular structure rather than one in chemical equilibrium.

Because most Eos sightlines lie on the efficient, CNM-dominated branch of the model, our radiation-dependent formation rate is similar to the
single-environment calibration used by \citet{Burkhart2025}: for this weak field the two calibrations have comparable normalizations and slopes. Formation remains an order of magnitude below destruction for any of these choices, so the conclusion that Eos is far from balance does not depend on the formation calibration.

\subsection{MBM 40}
\label{sec:mbm40}

MBM~40 is the only prominent CO-bright structure within the Eos boundary and provides an opportunity to examine how the molecular lifecycle changes in a denser environment. Unlike the extended CO-dark component, MBM~40 contains a more concentrated reservoir of molecular gas that is not fully traced by the atomic hydrogen column.

Within the CO contour, the GALFA-HI column is approximately $5\times10^{20}\ \rm cm^{-2}$, whereas the \textit{Planck} dust-based column reaches approximately $8\times10^{20}\ \rm cm^{-2}$. This difference indicates that a substantial fraction of the gas in the core is molecular and therefore not accounted for by the atomic hydrogen measurement alone.

Consequently, formation rates calculated using the atomic column alone underestimate the formation activity in MBM~40. When the dust-based total column is included, the core becomes a prominent formation feature within Eos at the native column-density resolution. This is consistent with the expectation that denser molecular structures support more efficient $\Htwo$ formation.

However, the destruction map cannot independently resolve the MBM~40 core. The FIMS/SPEAR smoothing radius toward this position is approximately $8^\circ$, whereas the CO-bright region covers only $\sim0.5\ \rm deg^2$, corresponding to approximately 0.3\% of the effective aperture area. Consequently, the matched-resolution formation-to-destruction ratio cannot be used to determine the local chemical balance within the core independently of its surroundings.

Thus, the native-resolution column-density analysis suggests that MBM~40 has enhanced formation activity relative to the more diffuse cloud. Nevertheless, the available fluorescent emission data cannot determine whether its molecular core is closer to chemical equilibrium than the surrounding CO-dark gas. Resolving this question requires higher-resolution measurements of the fluorescent emission.

\subsection{Observational Limitations and Future Prospects}

The primary observational limitation of this analysis is the spatial resolution of the FIMS/SPEAR destruction map. Although the formation rate can be calculated using column-density maps with arcminute resolution, the fluorescent emission is adaptively smoothed over angular scales of $6^\circ$--$9^\circ$ toward Eos. These correspond to physical scales of approximately 10--15 pc and therefore combine multiple physically distinct structures within each measurement. Consequently, the formation-to-destruction ratio can only be interpreted meaningfully at the coarser FIMS/SPEAR resolution. Small-scale variations in the formation rate, particularly within structures such as MBM~40, are not independently resolved in the destruction map.

A second limitation concerns the total hydrogen column density. The GALFA-HI measurement does not trace the molecular hydrogen itself, leading to an underestimate of the total gas column in the densest regions. Conversely, the single-temperature \textit{Planck} dust conversion adopted for consistency with \citet{Burkhart2025} is not a uniformly reliable absolute column-density estimator in the diffuse ISM. Improved total-column measurements will be important for accurately quantifying formation within individual molecular structures.

These limitations motivate higher-resolution FUV observations capable of spatially resolving $\Htwo$ fluorescent emission across molecular clouds. Future missions such as the Eos mission concept \citep{Hamden2022} are designed to obtain spatially resolved FUV spectroscopy of fluorescent $\Htwo$, allowing the destruction rate to be measured on scales comparable to those of existing atomic and molecular gas tracers.

Combined with high-resolution HI, CO, dust, and total-column measurements, such observations would provide a more complete picture of the molecular lifecycle across individual cloud substructures. In particular, they would allow us to determine whether dense CO-bright cores approach formation--destruction balance while the surrounding CO-dark material undergoes net molecular destruction. More broadly, applying this framework to additional nearby clouds will help establish how the balance between molecular formation and destruction depends on the local radiation field, gas environment, and evolutionary state of molecular structures.

\section{Conclusions}
\label{sec:conclusions}

We develop an observationally motivated framework for estimating spatially resolved H$_2$ formation rates in the multiphase interstellar medium using non-equilibrium \textsc{ramses} simulations. By relating the effective formation rate to total hydrogen column density, we construct a reduced model that captures the environmental dependence of $\Htwo$ formation while requiring only a small number of parameters. We summarize our main findings as follows:

\begin{itemize}
    \item \textbf{A one-parameter model provides a practical description of $\Htwo$ formation.} Across the simulated radiation field strengths, the effective formation rate follows a broken power-law relation with total hydrogen column density, reflecting the changing contributions of WNM and CNM gas. We develop a reduced prescription in which the transition column density, $\Ntrans$, captures the dominant environmental variation in this relation. This formulation provides a computationally simple way to estimate formation rates from column-density maps without explicitly resolving the underlying multiphase structure.
    
    \item \textbf{The transition column density traces the emergence of cold neutral gas and is primarily controlled by the strength of the radiation field.} We find that $\Ntrans$ approximately coincides with the column density at which the probability of encountering cold neutral medium (CNM) along a line of sight reaches 50\%. Across the radiation-field suite, the transition scales as $\Ntrans \propto \Gknot^{0.89}$, shifting to higher columns under stronger irradiation. Additional simulations indicate weaker dependencies on turbulent forcing and cosmic-ray ionization rate, with $\Ntrans \propto F^{-0.09}$ and $\Ntrans \propto \zeta^{0.09}$, respectively. Thus, the incident radiation field is the dominant environmental parameter controlling the transition over the ranges explored, although other physical conditions can also contribute.
    
    \item \textbf{The new radiation-calibrated model reduces systematic biases associated with the previous, fixed-field calibration model.} The model recovers integrated formation rates to within 40\% across the explored radiation field strengths, with differences of at most 16\% for the three projections at $\Gknot=0.2$, $0.4$, and $1$. Spatially resolved comparisons show that the largest discrepancies occur around the sharp transition of the WNM-CNM boundary. Nevertheless, the radiation-dependent prescription reduces the systematic low-column density over-prediction found when applying the single-radiation field calibration of \cite{Bialy2025} across different environments.
    
    \item \textbf{The framework enables spatially resolved estimates of $\Htwo$ formation and destruction from observationally constrained maps.} By combining total hydrogen column densities with constraints on the incident ultraviolet radiation field, the model provides a practical route to estimate where H$_2$ formation occurs within molecular clouds. Comparing these formation estimates with independently inferred destruction rates makes it possible to investigate spatial variations in the balance between H$_2$ production and photodissociation, rather than relying solely on cloud-integrated quantities.
    
    \item \textbf{Application to Eos reveals spatially varying chemical conditions and cloud-wide imbalance between $\Htwo$ formation and destruction.} Applying the framework to Eos, we find that H$_2$ destruction exceeds formation across the cloud, with the mean formation-to-destruction ratio of approximately 0.05. MBM 40 exhibits enhanced formation in the native-resolution maps, consistent with its denser molecular environment, although the limited resolution of the fluorescent emission prevents us from determining its local chemical balance. These results demonstrate how spatially resolved formation and destruction maps can reveal variations in molecular gas processing within a single cloud.
\end{itemize}

These results establish a practical connection between observable ISM properties and the processes that govern the lifecycle of $\Htwo$. By incorporating the leading dependence on the strength of the radiation field through $\Ntrans$, the model offers a simple means of estimating spatially resolved H$_2$ formation rates in environments where direct measurements are not available. Future applications to clouds spanning a broader range of metallicities, radiation field strengths, and dynamical conditions will be important for establishing the model's limits and extending its use to other galaxies. In order to do this, future work will utilize \textsc{starforge} to investigate the affect of different feedback mechanisms and cloud initial conditions.

\begin{acknowledgements}
B.B. acknowledges support from NSF grant AST-2009679 and NASA grant No. 80NSSC20K0500.
B.B. is grateful for the generous support by the David and Lucile Packard Foundation and the Alfred P. Sloan Foundation. 
B.B. thanks the Center for Computational Astrophysics (CCA) of the Flatiron Institute and the Mathematics and Physical Sciences (MPS) division of the Simons Foundation for support.  The Flatiron Institute is supported by the Simons Foundation.
T.E.D. acknowledges support for this work provided by NASA through the NASA Hubble Fellowship Program grant No. HST-HF2-51529 awarded by the Space Telescope Science Institute, which is operated by the Association of Universities for Research in Astronomy, Inc., for NASA, under contract NAS 5-26555.
S.B. acknowledges support from the ISF grant number 2071540, the GIF grant number I-1568-303.7/2024, the NSF-BSF grant number 2023761, and the Alon Fellowship prize for junior faculty.
\end{acknowledgements}

\appendix
\section{Detailed Fitting Procedure and Alternative Forms}
\label{appendix:fitting}

\begin{figure*}[h]
    \centering
    \includegraphics[width=\linewidth]{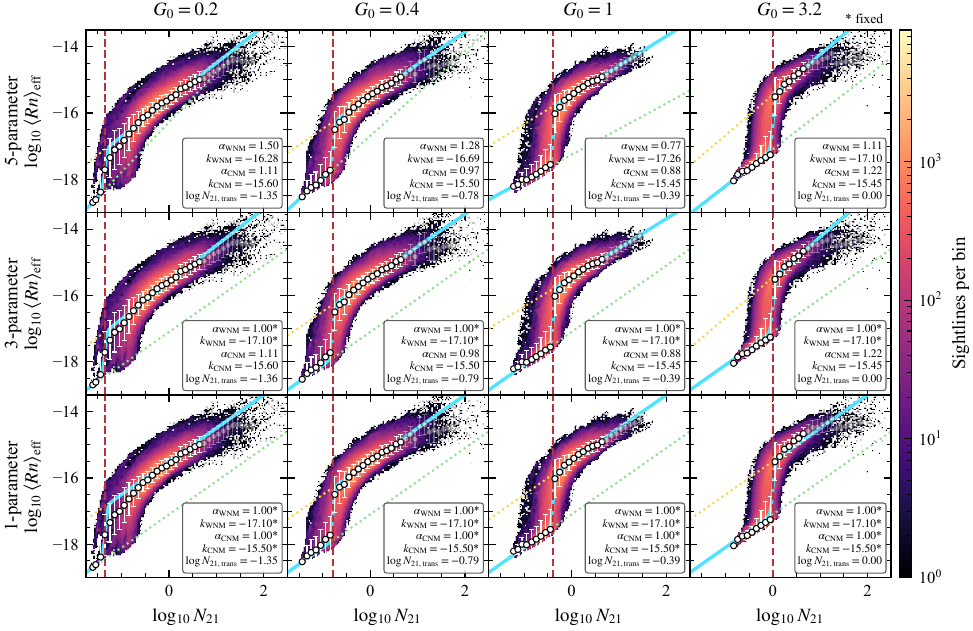}
    \caption{Effective $\Htwo$ formation rate ($\Rneff$) as a function of normalized total hydrogen column density ($\Ntwentyone$) for the four incident radiation fields. The rows show the fully free model with independently fitted parameters, the three-parameter model with WNM parameters fixed, and the one-parameter model in which only $\Ntrans$ varies between radiation environments. The color scale indicates the number of sightlines per bin; fitted branch parameters and transition columns are annotated in each panel. Asterisks identify the fixed parameters. The comparison illustrates how progressively constraining the model retains overall formation rate behavior while reducing the number of free parameters required to describe the radiation-field dependence.}
    \label{fig:fiducial-fits}
\end{figure*}

\begin{figure*}[h]
    \centering
    \includegraphics[width=\linewidth]{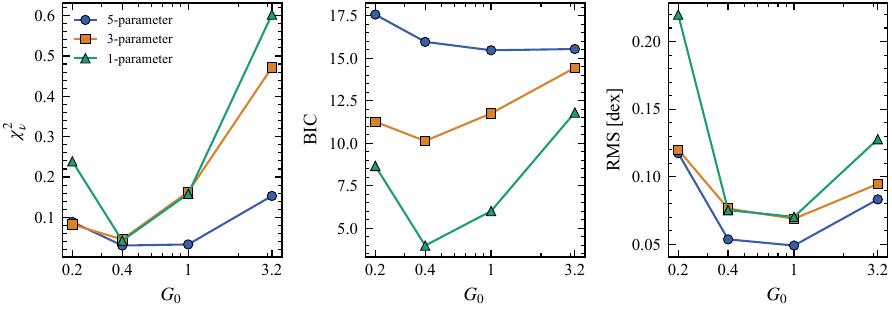}
    \caption{Comparison of the five-parameter, three-parameter, and one-parameter $\Htwo$ formation models as a function of incident radiation field ($\Gknot$). From left to right the panels show the reduced chi-squared statistic ($\chi_\nu^2$), Bayesian information criterion (BIC), and root-mean-square residual scatter (RMS, in dex). These diagnostics quantity the trade-off between model complexity and goodness of fit. The one-parameter model provides a compact description of the formation rate relation while retaining accuracy comparable to the more flexible models across the explored radiation fields.}
    \label{fig:fiducial-parameters}
\end{figure*}

The formation-rate model presented in Section~\ref{sec:model} was developed through a sequence of progressively simplified parameterizations. Our objective was to identify the simplest model that reproduces the effective $\Htwo$ formation rates measured in the \textsc{ramses} simulations while remaining practical for application to observational data. Here, we describe the alternative parameterizations considered and the rationale for adopting the final one-parameter formulation.

\subsection{Alternative Parameterizations}

We first fit the effective formation-rate relation independently for each incident radiation field, allowing the slopes, normalizations, and transition column density to vary freely. This approach provides the greatest flexibility for reproducing the simulated formation rates, but requires an independent calibration for each radiation environment. As shown in Figure~\ref{fig:fiducial-fits}, the resulting fits reproduce the measured relations well, but the best-fit parameters reveal that most of the model properties vary relatively little across the radiation-field suite.

In particular, the slopes and normalizations of the WNM-dominated and CNM-dominated branches remain approximately constant, whereas the transition column density exhibits a clear systematic dependence on $G_0$. This behavior suggests that the changing radiation field primarily shifts the location of the transition rather than substantially changing the overall shape of the formation-rate relation.

Motivated by this result, we next fix the power-law slopes and allow the normalizations and $N_{\rm trans}$ to vary. This reduced model reproduces the simulated relations with only a modest increase in residuals compared with the fully independent fits. However, the fitted normalization exhibits little systematic dependence on $G_0$, and its variation is comparable to the statistical uncertainty. Allowing this normalization to vary therefore provides limited additional predictive capability.

Finally, we fix the remaining model parameters and allow only $N_{\rm trans}$ to vary between radiation environments. The bottom row of Figure~\ref{fig:fiducial-fits} shows that this one-parameter formulation retains nearly the same overall agreement with the simulated formation-rate relations as the more flexible models. The reduction in model complexity is therefore achieved without a substantial loss of predictive accuracy over the simulated radiation fields.

\subsection{Model Complexity and Fit Quality}

To evaluate the trade-off between fit quality and model complexity, we compare the reduced $\chi^2$, Bayesian information criterion (BIC), and root-mean-square residual of the alternative parameterizations in Figure~\ref{fig:fiducial-parameters}. The reduced $\chi^2$ and RMS quantify the residual discrepancies between the fitted and simulated formation-rate relations, while the BIC penalizes models that introduce additional free parameters.

Although the fully flexible model can accommodate more variation by fitting each radiation field independently, the additional freedom provides limited improvement relative to the reduced formulations. In particular, allowing the normalization to vary in addition to $N_{\rm trans}$ does not reveal a comparably strong or systematic environmental trend. The one-parameter model therefore offers a favorable balance between goodness of fit and simplicity.

This reduction is particularly important for observational applications. A model requiring several independently calibrated parameters for each environment would be difficult to apply when the local gas-phase structure is unresolved. By fixing the parameters that remain approximately constant across the simulations, the final formulation requires only the transition column density to be specified for a given radiation field. The resulting prescription provides a compact mapping from total hydrogen column density to the effective H$_2$ formation rate.

\section{Numerical Resolution Study}
\label{appendix:resolution}

\begin{figure*}[h]
    \centering
    \includegraphics[width=\linewidth]{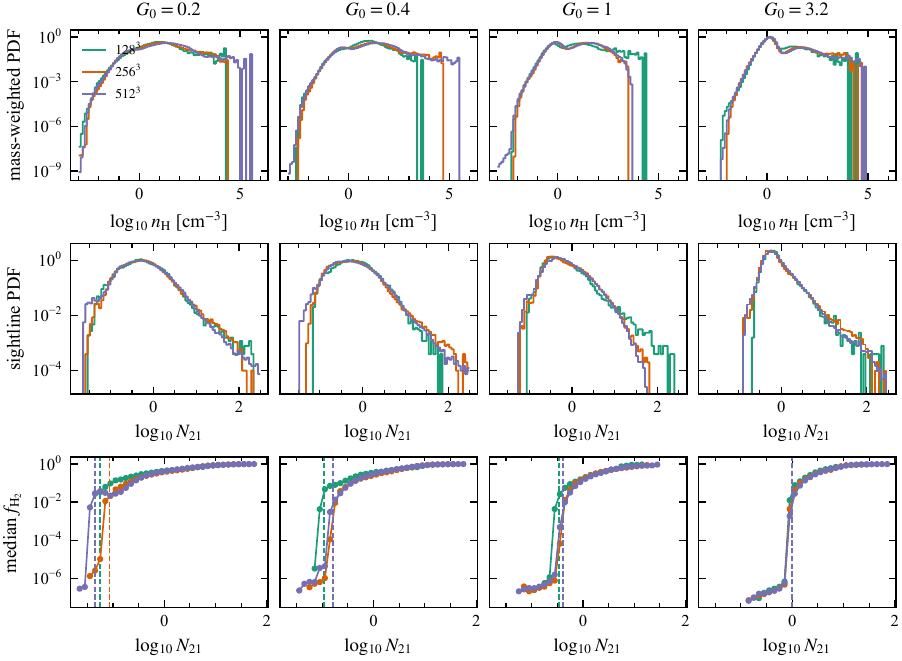}
    \caption{Comparison of gas properties in the $128^3$, $256^3$, and $512^3$ \textsc{ramses} simulations for incident FUV radiation fields $\Gknot=0.2,\ 0.4,\ 1.0,\ \rm and \ 3.2$, arranged from left to right. The rows show the mass-weighted density distribution, the distribution of total hydrogen column density along sightlines, and the median molecular hydrogen fraction as a function of column density. Line colors distinguish the numerical resolution. The comparison assesses how the density structure, column-density distribution, and molecular fraction depend on spatial resolution.}
    \label{fig:res-properties}
\end{figure*}

\begin{figure*}[h]
    \centering
    \includegraphics[width=\linewidth]{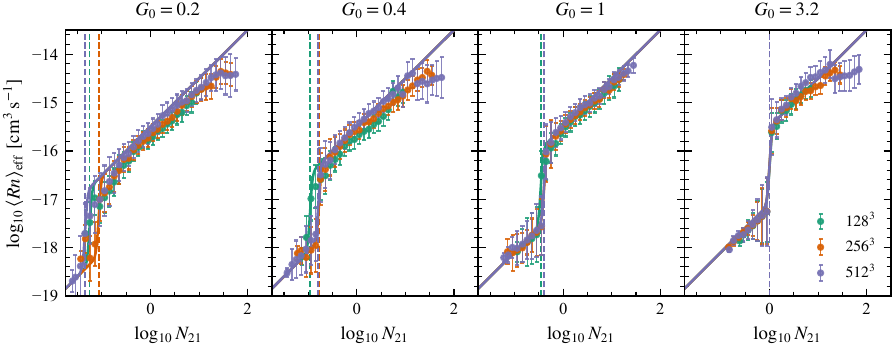}
    \caption{Effective $\Htwo$ formation rate ($\Rneff$) as function of normalized total hydrogen column density for the $128^3$, $256^3$, and $512^3$ \textsc{ramses} simulations. Each panel corresponds to one incident radiation field, $\Gknot = 0.2,\ 0.4,\ 1.0,\ \rm and \ 3.2$. Points show the inferred modal formation rates in column-density bins, with error bars indicating the associated dispersion or uncertainty, solid curves show the fitted relations, and vertical dashed lines mark the inferred transition columns. The overall formation rate relation is similar across resolutions, although differences at low column densities indicate residual sensitivity to numerical resolution.}
    \label{fig:res-fits}
\end{figure*}

\begin{figure*}[h]
    \centering
    \includegraphics[width=0.5\linewidth]{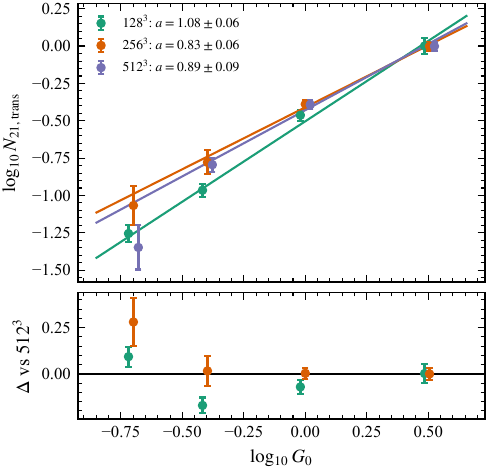}
    \caption{Transition column density ($\Ntrans$) as function of incident radiation field ($\Gknot$) for the $128^3$, $256^3$, and $512^3$ \textsc{ramses} simulations. The upper panel shows the measured transition columns and their best-fitting power-law relations with fitted slopes and intercepts, with uncertainties indicated in the legend. The lower panel shows the difference ($\log_{10}\Ntrans$) relative to the $512^3$ simulations. The results test the numerical robustness of the inferred dependence of the transition column on the radiation field.}
    \label{fig:res-Ntrans}
\end{figure*}

We assess the numerical sensitivity of the formation-rate relation by comparing simulations performed on $128^3$, $256^3$, and $512^3$ grids. For each resolution, we examine the gas distributions, the effective formation rate as a function of total hydrogen column density, and the inferred transition column density across the four incident radiation fields.

\subsection{Gas Distributions and Formation Rates}

Figure~\ref{fig:res-properties} compares the mass-weighted density distributions, the line-of-sight hydrogen column density distributions, and the median molecular fraction as a function of column density for the three resolutions. The distributions retain broadly similar shapes and characteristic features, indicating that the large-scale gas structure and its relationship to the molecular fraction are reasonably consistent across the simulations. The most noticeable differences occur in the tails and cutoffs of the distributions, where the representation of density contrasts and small-scale structure is more sensitive to resolution.

Figure~\ref{fig:res-fits} compares the effective formation-rate relations inferred at each resolution. The overall dependence on column density and the transition between the low density and high density regimes remain apparent across the three grids. Although differences in the detailed distributions and fitted transition locations persist, the qualitative behavior of the formation-rate relation is not restricted to the highest-resolution simulation.

\subsection{Resolution Dependence of the Transition Column Density}

Figure~\ref{fig:res-Ntrans} shows the fitted transition column density as a function of $G_0$ for each resolution. The best-fit power-law exponents are
\begin{align}
    N_{\rm trans} &\propto G_0^{0.89 \pm 0.06}
        && (128^3), \\
    N_{\rm trans} &\propto G_0^{0.82 \pm 0.06}
        && (256^3), \\
    N_{\rm trans} &\propto G_0^{0.89 \pm 0.09}
        && (512^3).
\end{align}

The fitted normalizations remain similar across the three resolutions, and all three fits recover an increasing transition column density with increasing radiation field strength. However, the inferred exponent is not identical at each resolution, indicating that the precise scaling retains some numerical sensitivity

The differences relative to the $512^3$ simulation are generally smaller at higher radiation fields, with the largest departures occurring toward the low-$G_0$ end of the parameter range. These departures are not strictly monotonic with resolution, suggesting that the remaining differences cannot be described simply as a systematic shift toward a converged value as the grid is refined.

Overall, the resolution study supports the robustness of the principal result: the transition column density increases with the incident radiation field, and the formation-rate relation retains its characteristic form across the resolutions examined. The similar fitted normalizations and consistent positive slopes indicate that the radiation dependence is not solely an artifact of the adopted grid. Nevertheless, the differences in the fitted exponents and in the tails of the gas distributions motivate caution when interpreting the precise scaling or the detailed structure of the lowest-column-density gas.

\section{Turbulence and Cosmic-Ray Ionization Runs}
\label{app:CRIR-turb}

\begin{figure*}
    \centering
    \includegraphics[width=\linewidth]{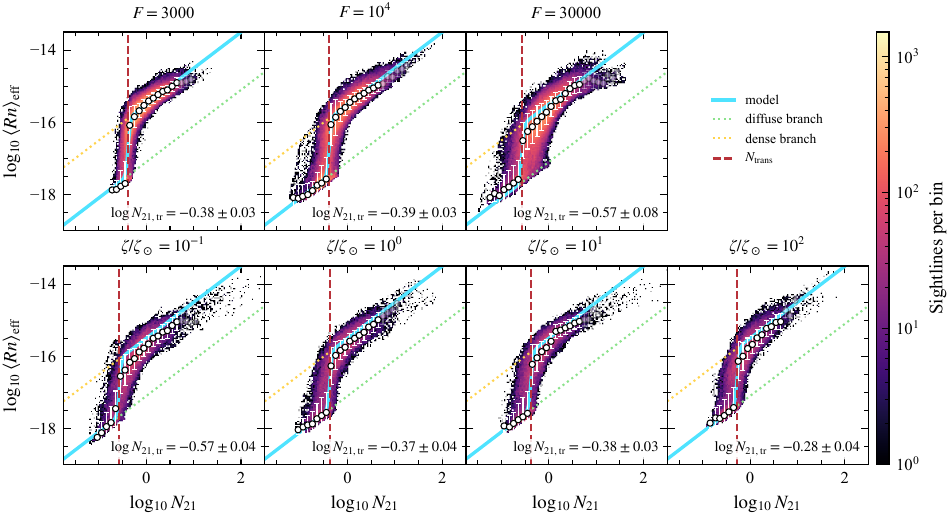}
    \caption{Effective $\Htwo$ formation rate ($\Rneff$) as a function of normalized total hydrogen column density for the additional turbulence simulations (top row) and cosmic-ray ionization simulations (bottom row). The top panels show turbulent forcing strengths $F=3\times10^3,\ 10^4,\ \rm and \ 3\times10^4$ and the bottom panels show CRIR $\zeta/\zeta_{\odot}=0.1,\ 1,\ 10,\ \rm and \ 100$. The color scale indicates the number of sightlines per bin. The fitted transition column density is annotated in each panel, along with the fitted model, including its WNM- and CNM-dominated branches. The simulations preserve the broad form of the formation-rate relation, while changes in $F$ and $\zeta$ are primarily reflected in shifts of $\Ntrans$.}
    \label{fig:turbzeta-fits}
\end{figure*}

\begin{figure}
    \centering
    \includegraphics[width=0.5\linewidth]{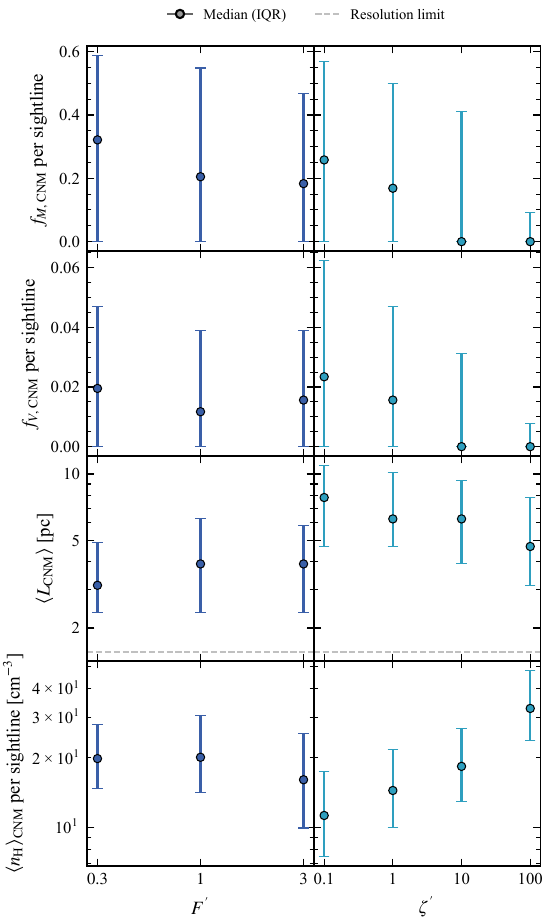}
    \caption{CNM properties measured in the additional \textsc{ramses} simulations as a function of turbulent forcing parameter $F$ (top row) and cosmic-ray ionization rate relative to the adopted solar-neighborhood value $\zeta/\zeta_{\odot}$ (bottom row). From left to right, the panels show the CNM mass fraction, CNM volume fraction, characteristic CNM structure length, and CNM density. The simulations use $256^3$ and $128^3$ grids for the turbulence and CRIR, respectively. The suites vary their indicated environmental parameter while holding the remaining simulation parameters fixed. These diagnostics illustrate how turbulence and cosmic-ray ionization modify the amount, scale, and density of cold gas, providing physical context for the corresponding shifts in $\Ntrans$.}
    \label{fig:turbzeta-CNM}
\end{figure}

To examine whether the reduced formation-rate model remains applicable beyond the fiducial radiation-field suite, we perform additional simulations varying the turbulent forcing parameter $F$ and the cosmic-ray ionization rate (CRIR), $\zeta$. These simulations use $128^3$ grids and are analyzed using the same procedure as the fiducial models. The turbulence suite contains three simulations with $F=3\times10^3$, $10^4$, and $3\times10^4$, while the CRIR suite contains four simulations with $\zeta/\zeta_\odot=0.1$, $1$, $10$, and $100$, where $\zeta_\odot$ is the adopted solar-neighborhood reference rate.

\subsection{Turbulent Forcing Runs}

\begin{table}[h]
    \centering
    \begin{tabular}{|cccccc|}
        \hline
        F [kpc Myr$^{-2}$]& $N_{\rm trans}$ [cm$^{-2}$] & $\mathcal{M}_{\rm s}$ &$\mathcal{M}_{\rm A}$&$\mathcal{M}_{\rm s, CNM}$ &$\mathcal{M}_{\rm s, WNM}$\\
        \hline
        $3\times10^3$ & $4.13\times10^{20}$ & 1.03 & 0.71 & 5.47 & 0.761 \\
        $1\times10^4$ & $4.08\times10^{20}$ & 1.97 & 1.01 & 12.2 & 1.33 \\
        $3\times10^4$ & $2.68\times10^{20}$& 4.34 & 1.42 & 20.8 & 3.51 \\
        \hline
    \end{tabular}
    \caption{Turbulent forcing simulations and their corresponding transition column densities and turbulent diagnostics. $F$ denotes the turbulent forcing amplitude, $\Ntrans$ is the fitted transition column density, $\mathcal{M_{\rm s}}$ is the global sonic Mach number, $\mathcal{M_{\rm A}}$ is the global Alfvénic Mach number, and $\mathcal{M}_{\rm s,CNM}$ and $\mathcal{M}_{\rm s, WNM}$ are the sonic Mach numbers of the cold and warm neutral medium, respectively. Increasing the forcing amplitude drives the gas toward more strongly supersonic conditions and increases the Alfvénic Mach number.}
    \label{tab:mach-nums}
\end{table}

As shown in Table~\ref{tab:mach-nums}, the forcing amplitude $F$ increases from $3\times10^3$ to $3\times10^4$ which causes the global sonic Mach number to rise from $1.03$ to $4.34$, indicating a transition from transonic to strongly supersonic turbulence. This increase is also reflected in the phase-specific Mach numbers, with the WNM becoming increasingly supersonic ($\mathcal{M}_{\rm s, WNM} = 0.761$ -- $3.51$), while the CNM remains highly supersonic throughout the suite ($\mathcal{M}_{\rm s, CNM} = 5.47$ -- $20.8$). The Alfvénic Mach numbers also increase, which indicate a progression from sub-Alfvénic to super-Alfvénic turbulent motions relative to the adopted magnetic field. Thus, a stronger turbulent forcing produces a substantial change in the dynamical state of the gas, affecting both the compressibility of the flow and the relative importance of the magnetic field. These changes provide context for interpreting the transition column densities and structural properties of the CNM. 

Figure~\ref{fig:turbzeta-fits} shows the effective formation-rate relations for the three turbulent forcing strengths. Despite the variation in forcing, the relations retain the same general behavior as the fiducial models. Their principal differences are captured by changes in $N_{\rm trans}$, without requiring substantial changes to the remaining model parameters.

The fitted transition column density follows the approximate scaling
\begin{equation}
    N_{\rm trans} \propto F^{-0.09}.
    \label{eq:ntrans-turbulence-app}
\end{equation}

This relatively shallow dependence indicates that turbulent forcing produces a systematic but modest shift in the transition. Across the order of magnitude spanned by the forcing parameter, the fitted relation corresponds to slight decreases in $N_{\rm trans}$ by a factor of approximately $1.54$.

Turbulence can alter the density distribution and spatial arrangement of the gas, potentially changing the amount and structure of cold material along individual sightlines. The persistence of the same general formation-rate relation suggests that, over the forcing range explored here, these changes can be represented primarily through the minimal shift in the transition column density. The model therefore remains a useful reduced description even when the dynamical conditions differ from those of the fiducial simulations.

\subsection{Cosmic-Ray Ionization Rate Runs}

Figure~\ref{fig:turbzeta-fits} also shows the formation-rate relations for the four cosmic-ray ionization rates. As in the turbulence suite, the relations preserve the overall behavior of the fiducial model, whereas the transition column density shifts with the adopted ionization rate. The fitted dependence is
\begin{equation}
    N_{\rm trans} \propto
    \left(\frac{\zeta}{\zeta_\odot}\right)^{0.09}.
    \label{eq:ntrans-crir-app}
\end{equation}
The small exponent indicates that $N_{\rm trans}$ is only weakly sensitive to CRIR in the range explored. Even substantial changes in the ionization rate produce comparatively modest shifts in the transition column density.

The turbulence and CRIR results demonstrate that the same general functional form describes the effective formation-rate relationship across the additional simulation suites. Changes in these parameters modify the inferred transition column density, but do not require a separate model with substantially different slopes or normalizations. The fitted scalings,
\begin{equation}
    N_{\rm trans}\propto G_0^{0.89}, \qquad
    N_{\rm trans}\propto F^{-0.09}, \qquad
    N_{\rm trans}\propto
    \left(\frac{\zeta}{\zeta_\odot}\right)^{0.09},
\end{equation}
We therefore identify the incident radiation field as the strongest influence on the transition among the parameters and ranges considered here.

\subsection{CNM Properties Across the Additional Simulation Suites}

To interpret the changes in $N_{\rm trans}$, we also examine how the CNM responds to variations in turbulent forcing and cosmic-ray ionization. Figure~\ref{fig:turbzeta-CNM} compares the CNM mass fraction, volume fraction, characteristic length scale, and density in the additional simulations.

These diagnostics provide complementary information to formation-rate fits. The CNM mass and volume fractions quantify the contribution of cold gas to the overall mass and volume budgets, while their characteristic length scale and density describe changes in the structure of the cold phase. Variations in these properties demonstrate that changes in the transition column density occur along with changes in the thermodynamic and structural properties of the CNM.

Despite these changes, the formation-rate relations remain well described by the same reduced functional form. This result suggests that the transition column density provides a useful summary of how changes in physical conditions shift the effective formation-rate relationship. The CNM diagnostics also emphasize that the transition is not determined by column density alone at the level of individual sightlines: different environmental conditions can alter the underlying gas structure even when the same functional form remains applicable.

Taken together, the turbulence and CRIR experiments extend the reduced model beyond the fiducial radiation-field suite and identify the transition column density as a common parameter for describing environmental shifts in the simulated formation-rate relation. The weaker dependencies on turbulent forcing and CRIR, compared with the radiation-field dependence, support prioritizing $G_0$ when applying the model to observations, while recognizing that additional calibration may be required in environments with substantially different physical conditions.

\bibliography{refs}
\end{document}